\documentclass{article}

\usepackage{PRIMEarxiv}

\usepackage[utf8]{inputenc} 
\usepackage[T1]{fontenc}    
\usepackage{hyperref}       
\usepackage{url}            
\usepackage{booktabs}       
\usepackage{amsfonts}       
\usepackage{amsmath}
\usepackage{nicefrac}       
\usepackage{microtype}      
\usepackage{fancyhdr}       
\usepackage{graphicx}       
\usepackage{tabularray}
\usepackage{array}
\usepackage{mathrsfs}
\usepackage{xcolor}
\usepackage{multirow}
\usepackage{subcaption}
\usepackage{textcomp}
\usepackage{adjustbox}
\usepackage{tabularx}
\graphicspath{{media/}}     

\title{DiffHYPER: Differentiable Finite Element Framework for Region-Specific Multiaxial Hyperelastic Characterization of Human Brain Tissue
}

\author{
Saikat Pal$^{1,\dagger}$,
Umesh Gautam$^{1,\dagger}$,
Vanshika Arora$^{2}$,
Sanjeev Lalwani$^{2}$,
Ashish Suri$^{3}$,
Sitikantha Roy$^{1,4,*}$
\\[1.2ex]
$^{1}$Department of Applied Mechanics, Indian Institute of Technology Delhi,\\
Hauz Khas, New Delhi 110016, Delhi, India
\\[0.5ex]
$^{2}$Department of Forensic Medicine, All India Institute of Medical Sciences Delhi,\\
Ansari Nagar, New Delhi 110029, Delhi, India
\\[0.5ex]
$^{3}$Department of Neurosurgery, All India Institute of Medical Sciences Delhi,\\
Ansari Nagar West, New Delhi 110029, Delhi, India
\\[0.5ex]
$^{4}$Yardi School of Artificial Intelligence, Indian Institute of Technology Delhi,\\
Hauz Khas, New Delhi 110016, Delhi, India
\\[1.2ex]
$^{\dagger}$These authors contributed equally.
\\[0.5ex]
$^{*}$Corresponding author:
\texttt{sroy@am.iitd.ac.in}
}

\begin{document}
\begin{center}
    {\small\scshape A Preprint}
\end{center}
\maketitle

\begin{abstract}
The region-specific estimation of mechanical parameters describing the heterogeneity of the human brain is critical for building realistic digital twins to assist in neurosurgical planning. However, the mechanical properties of anatomically distinct regions of the human brain under realistic multiaxial loading conditions remain largely unexplored. Moreover, existing inverse pipelines for parameter estimation are computationally expensive due to their reliance on finite difference-based gradient approximations. In this study, we have performed multiaxial multimodal loading experiments on 23 anatomical regions of the human brain and introduced \texttt{DiffHYPER}, a GPU-accelerated, differentiable inverse finite element framework to estimate unified hyperelastic Ogden material model parameters. In this workflow, gradients are computed using automatic and implicit differentiation rather than finite differences. The results showed that gray matter was consistently stiffer than white matter across all lobes, with the occipital lobe showing a significantly greater gray–white matter stiffness difference. The statistical analysis showed cortical gray matter properties varied across lobes, whereas white matter properties were homogeneous. The results also indicated that the human brain is bilaterally symmetric in mechanical behavior. Our parameter sensitivity analysis further revealed a decoupled interpretation of constitutive response to such combined loading conditions. The resulting unified parameter sets will help to execute realistic computational heterogeneous human brain simulations, which will be well accustomed to combined loading modes. 
\end{abstract}


\section{Introduction}
The human brain is the most complex and enigmatic organ in the body, with billions of neurons working in concert to regulate every physiological and cognitive function. This intricate structure remains highly vulnerable to damage arising from mechanical forces during external trauma \cite{awasthi2024review, macmanus2022material} as well as from neurological disorders \cite{gautam2026biomechanical, budday2020fifty}, both of which can manifest as aberrant behavior and impaired function. A mechanistic understanding of brain tissue behavior is therefore essential to elucidating the biomechanics underlying such injuries and disorders, and forms the basis for developing preventive and diagnostic tools, including injury prediction models and surgical planning platforms \cite{awasthi2020biomechanical, macmanus2022material}. Accurate constitutive modeling of brain tissue is a fundamental requirement for reliable computational simulations.

Brain tissue exhibits a multifaceted mechanical response characterized by regional heterogeneity, nonlinearity, viscoelasticity, incompressibility, anisotropy, strain stiffening, and tension–compression asymmetry \cite{antonovaite2018indentation, budday2017mechanical, velardi2006tension, li2020shear, macmanus2017region}.  While a broad consensus exists on several of these properties, the mechanical distinction between gray and white matter remains debated \cite{arbogast1998material, budday2017mechanical, budday2015indentation, prange2002regional}. Moreover, no study to date has reported a comprehensive mechanical characterization of the entire brain from a single species that could serve as a unified dataset for computational modeling.

Most existing studies, however, have relied on uniaxial loading protocols, which fail to capture realistic physiological mechanical conditions \cite{Navindaran2023, Nosrati2025}. To address this gap, Budday et al. \cite{budday2017mechanical} attempted to combine tension/compression with shear by applying them sequentially along one orthogonal direction on human brain white matter specimens; however, this sequential approach still does not represent a truly realistic loading scenario. A clear need therefore remains for experimental and computational studies that incorporate simultaneous, multiaxial mechanical loading to better reflect physiological conditions.

Among the various constitutive frameworks proposed, Ogden-type hyperelastic models have emerged as a robust choice for representing the nonlinear mechanical response of brain tissue at large deformations \cite{miller2000mechanical,mihai2015comparison,budday2017mechanical, hosseini2019compressible, hinrichsen2023inverse}. These models have been successfully employed to capture key features such as strain stiffening and tension–compression asymmetry, and they remain compatible with finite element (FE) implementations used in large-scale brain simulations. However, the predictive capability of such models depends critically on the accuracy of the identified material parameters. It has been repeatedly demonstrated that parameters calibrated from a single loading mode, such as uniaxial compression or shear, are insufficient to reproduce the multiaxial mechanical response of human brain tissues \cite{budday2017mechanical, greiner2021poro, jin2013comprehensive, hinrichsen2023inverse}.

A few studies have convincingly shown that region-specific parameter identification leads to improved fidelity in brain mechanics simulations \cite{griffiths2023importance,griffiths2024comparison,tueni2026region, tueni2026towards}. Least-squares optimization remains the most frequently employed method for calibrating model parameters; however, it is unable to precisely capture the inhomogeneous deformation fields induced by specimen geometry and boundary conditions \cite{awasthi2022material}. Inverse finite element approaches have addressed this challenge effectively by explicitly accounting for such inhomogeneities \cite{voyiadjis2018hyperelastic, felfelian2019determining,budday2020fifty}. Nevertheless, existing inverse frameworks typically rely on gradient-free optimization strategies, such as Nelder–Mead, genetic algorithms, or Bayesian optimization—which scale poorly with increasing parameter dimensionality and require a large number of expensive forward FE solves \cite{martins2022engineering}.

In parallel, advances in differentiable programming and automatic differentiation (AD) have opened new avenues for solving inverse problems in computational mechanics \cite{xue2023jax}. Differentiable FE frameworks enable the exact and efficient computation of sensitivities of model outputs with respect to material parameters, eliminating the need for finite-difference approximations or hand-derived adjoint equations. Recent developments such as JAX-FEM have demonstrated the feasibility of fully differentiable, GPU-accelerated FE solvers that support nonlinear materials and large-scale three-dimensional simulations \cite{xue2023jax}. Similar ideas have been successfully applied to inverse plasticity and material calibration problems, where adjoint-based gradients significantly reduce computational cost and improve robustness compared to gradient-free approaches \cite{hu2025efficient,hu2025efficient2, xu2026difflib}. Despite these advances, to the author's knowledge, differentiable FE frameworks have not yet been systematically integrated to model nonlinear hyperelasticity. In particular, there remains a lack of studies that (i) leverage multiaxial multimodal experimental data of human brain tissue, (ii) resolve regional heterogeneity across the whole human brain, and (iii) employ end-to-end automatic differentiation to efficiently identify nonlinear hyperelastic material parameters.

In this work, we address these gaps by presenting a combined experimental–computational framework for the inverse identification of region-specific brain tissue mechanics. To this end, we perform multiaxial multimodal mechanical experiments on specimens extracted from 23 distinct anatomical regions spanning the entire human brain, enabling, to our knowledge, the first comprehensive characterization of multiaxial mechanical behavior across the whole organ. To identify the underlying constitutive parameters, we develop \texttt{DiffHYPER}, a GPU-accelerated differentiable inverse FE framework based on JAX-FEM, in which the forward nonlinear FE problem and the inverse optimization loop are fully integrated through AD and adjoint-based gradient evaluation; the brain tissue is modeled using a two-term Ogden hyperelastic formulation, with gradients of the objective function with respect to the material parameters computed exactly within the differentiable framework. This tightly coupled forward–inverse architecture eliminates the need for finite differences or gradient-free optimization altogether, enabling efficient and scalable parameter estimation while rigorously accounting for experimental boundary conditions and inhomogeneous deformation fields. By combining whole-brain multiaxial multimodal experimental data with a differentiable inverse FE pipeline, this work provides new insights into the regional mechanical heterogeneity of human brain tissue and establishes a general, high-fidelity, data-driven methodology for calibrating nonlinear constitutive models of soft biological materials.

\section{Methodology}
\subsection{Sample preparation}
Brain samples were collected from five human cadavers (four males and one female, aged 31–60 years) within 24 hours of death (Table \ref{cadaver list}). Written informed consent was obtained from the close relatives of the deceased, and the study was approved by the Institute Ethics Committee (Ref. No. IEC-842/07.08.2020). None of the subjects had a history of neurological disorders, and all died of natural causes. The whole brain was extracted from the cranial vault (Fig. \ref{fig:Exp_setup}a), and cubic samples of 8–10 mm in size were dissected from 23 anatomical regions (Table \ref{region list}) by an expert medical professional from our team. As our primary objective was to characterize regional variation within a single brain, the tissue was assumed to be direction-independent \cite{budday2017mechanical}, and samples were therefore collected without regard to a specific orientation. Specimens were stored in normal saline solution (0.9\% NaCl) at 4$^\circ$C prior to testing, thawed at room temperature for 1 h before testing, and trimmed into cubic samples of approximately 5$\pm$1 mm size immediately beforehand to preserve their dimensions. To examine the effect of preservation medium on the mechanical response, specimens from one batch were stored in formalin solution and tested under protocols identical to those used for the remaining four batches stored in normal saline. All instruments and gloves were kept hydrated with saline solution throughout handling to prevent tissue adherence and damage to the delicate brain samples. All experiments were completed at room temperature within 60 hours of death.

\begin{table}[h!]
\centering
\caption{Demographic information of the subjects (* Formalin stored)}
\label{cadaver list}
\begin{tblr}{
  cells = {c},
  row{1} = {},
  hline{1-2,7} = {-}{},
}
Brain no & Age & Sex & Cause of Death   \\
1*       & 33  & M   & Cerebral Hypoxia \\
2        & 60  & F   & Burn sepsis      \\
3        & 31  & M   & Burn sepsis      \\
4        & 49  & M   & Cardiac arrest   \\
5        & 36  & M   & Cardiac arrest   
\end{tblr}
\end{table}

\begin{figure}[htbp]
    \centering

    \begin{subfigure}[t]{0.35\textwidth}
        \centering
        \includegraphics[height=5.0cm]{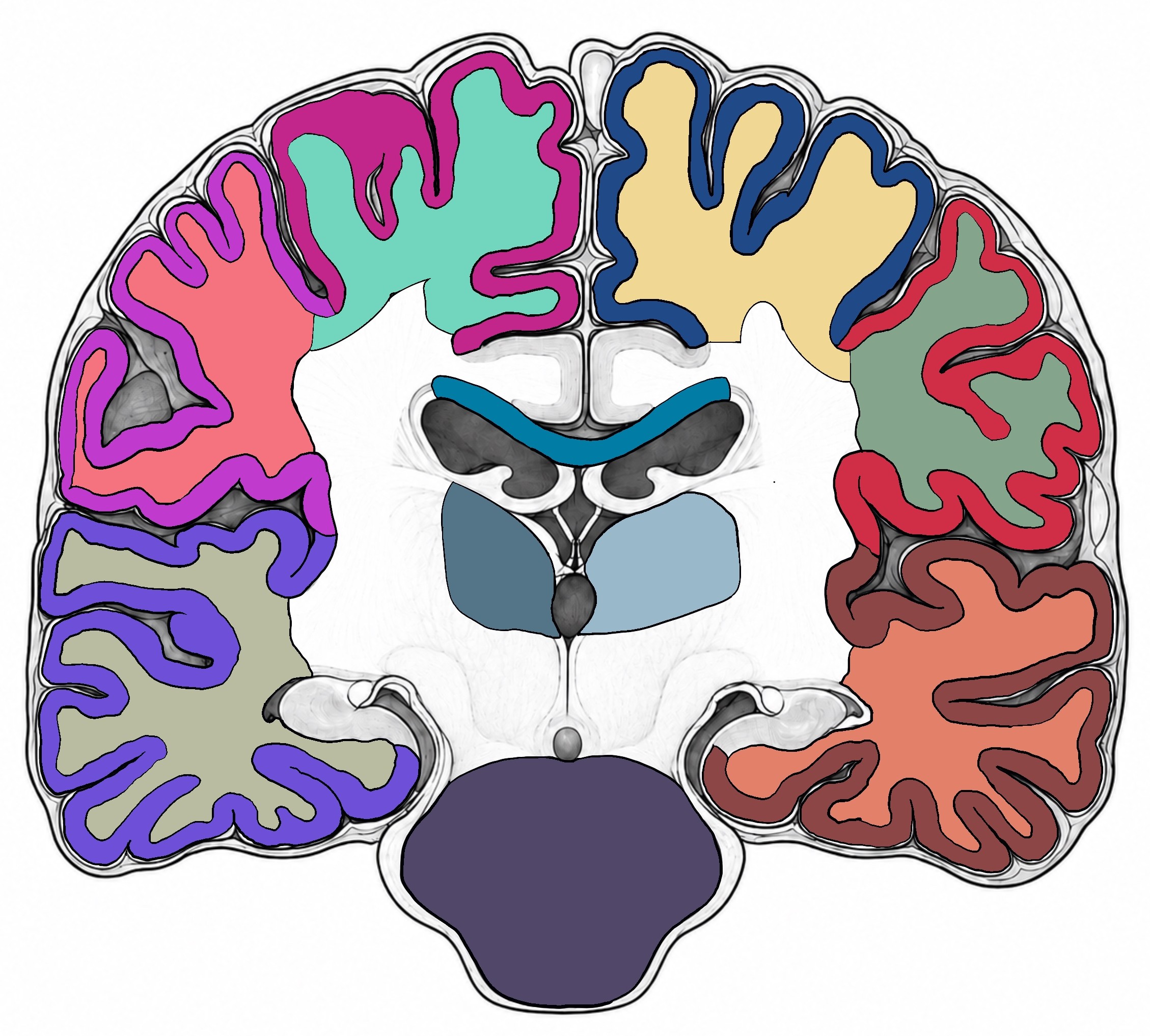}
        \caption{}
        \label{fig:a}
    \end{subfigure}
    \hfill
    \begin{subfigure}[t]{0.39\textwidth}
        \centering
        \includegraphics[height=5.0cm]{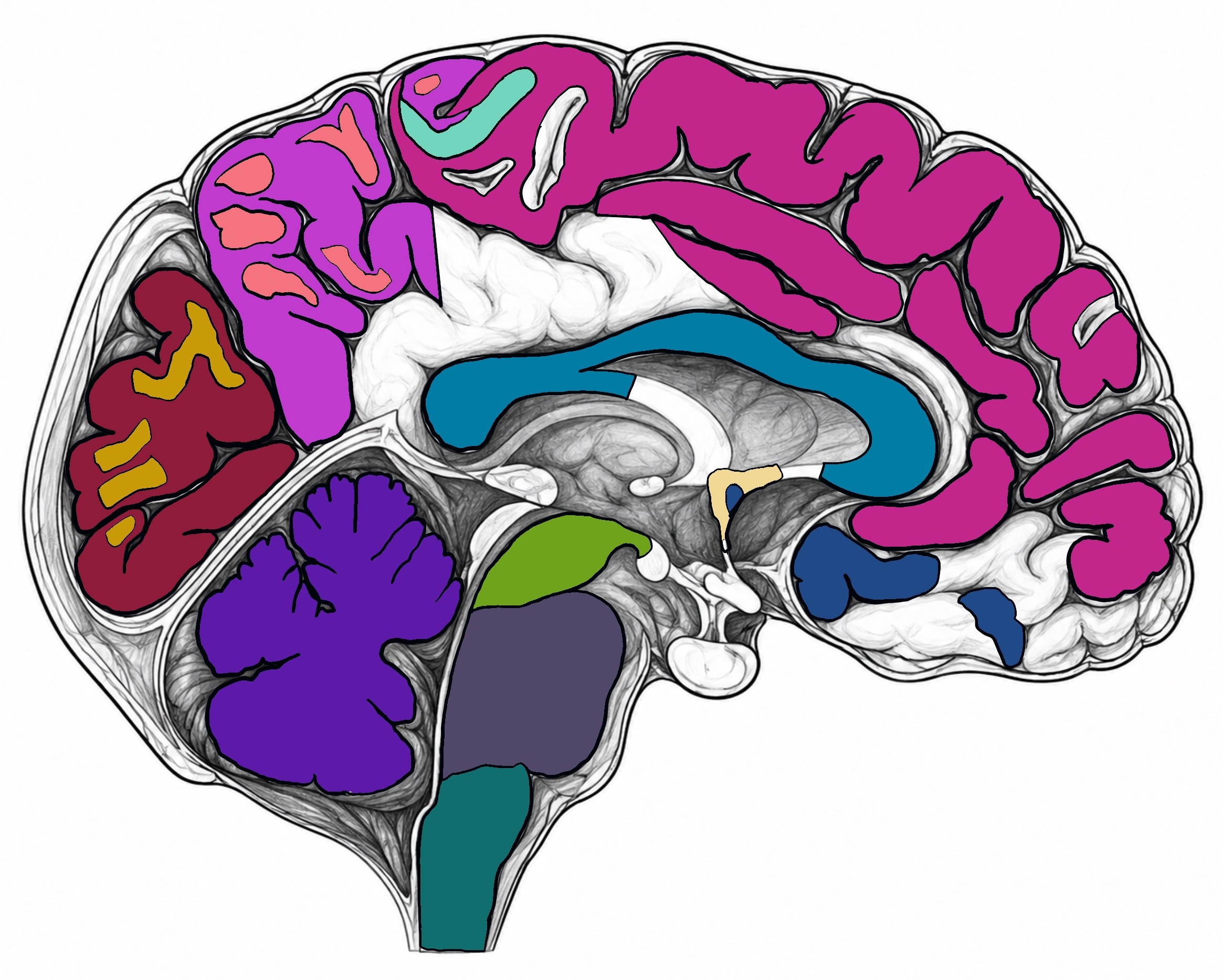}
        \caption{}
        \label{fig:b}
    \end{subfigure}
    \hfill
    \begin{subfigure}[t]{0.24\textwidth}
        \centering
        \includegraphics[height=5.0cm]{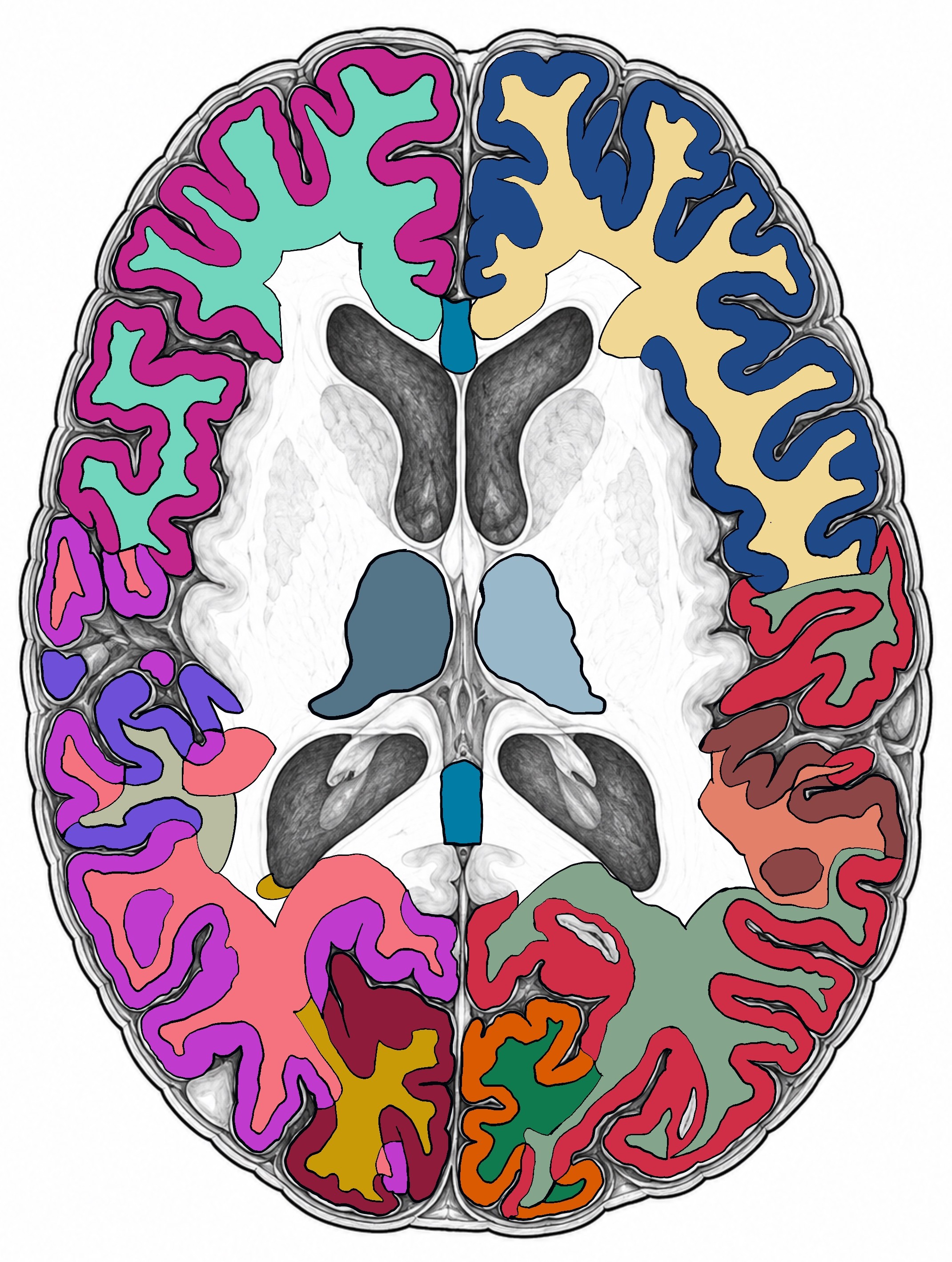}
        \caption{}
        \label{fig:c}
    \end{subfigure}


    \begin{subfigure}[t]{\textwidth}
        \centering
        \includegraphics[width=\linewidth]{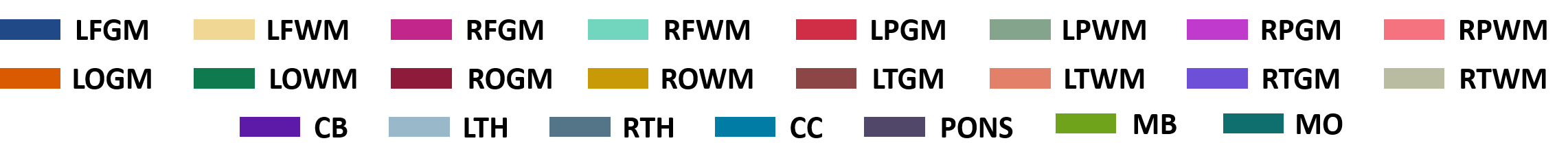}
        \label{fig:d}
    \end{subfigure}
    \caption{23 different anatomical regions of the human brain showing the locations of sample extraction in a) coronal, b) sagittal, and c) transverse planes.}
    \label{fig:combined}
\end{figure}

\begin{table}[h!]
\centering
\caption{Different Regions of the Brain and their Abbreviations}
\label{region list}
\begin{tabular}{lcl}
\hline
                              &Abbreviation & Full name                  \\ \hline
\multirow{4}{*}{Frontal lobe} & LFGM         & Left Frontal Gray Matter   \\
&LFWM         & Left Frontal White Matter  \\
&RFGM         & Right Frontal Gray Matter  \\
&RFWM         & Right Frontal White Matter \\ \hline
\multirow{4}{*}{Parietal lobe} & LPGM         & Left Parietal Gray Matter   \\
&LPWM         & Left Parietal White Matter  \\
&RPGM         & Right Parietal Gray Matter  \\
&RPWM         & Right Parietal White Matter \\ \hline
\multirow{4}{*}{Occipital lobe} & LOGM         & Left Occipital Gray Matter   \\
&L0WM         & Left Occipital White Matter  \\
&ROGM         & Right Occipital Gray Matter  \\
&ROWM         & Right Occipital White Matter \\ \hline
\multirow{4}{*}{Temporal lobe} & LTGM         & Left Temporal Gray Matter   \\
&LTWM         & Left Temporal White Matter  \\
&RTGM         & Right Temporal Gray Matter  \\
&RTWM         & Right Temporal White Matter \\ \hline
\multirow{3}{*}{Deep Midline Supratentorial Structures} & CC           & Corpus Callosum \\
&LTH          & Left Thalamus \\
&RTH          & Right Thalamus \\ \hline
\multirow{4}{*}{Infratentorial Structures} & CB           & Cerebellum \\
&MB           & MidBrain \\
&PONS           & Pons \\
&MO           & Medulla Oblongata \\ \hline
\end{tabular}
\end{table}

\subsection{Experimental Protocol}
\begin{figure}[h!]
    \centering
    \includegraphics[width=\textwidth]{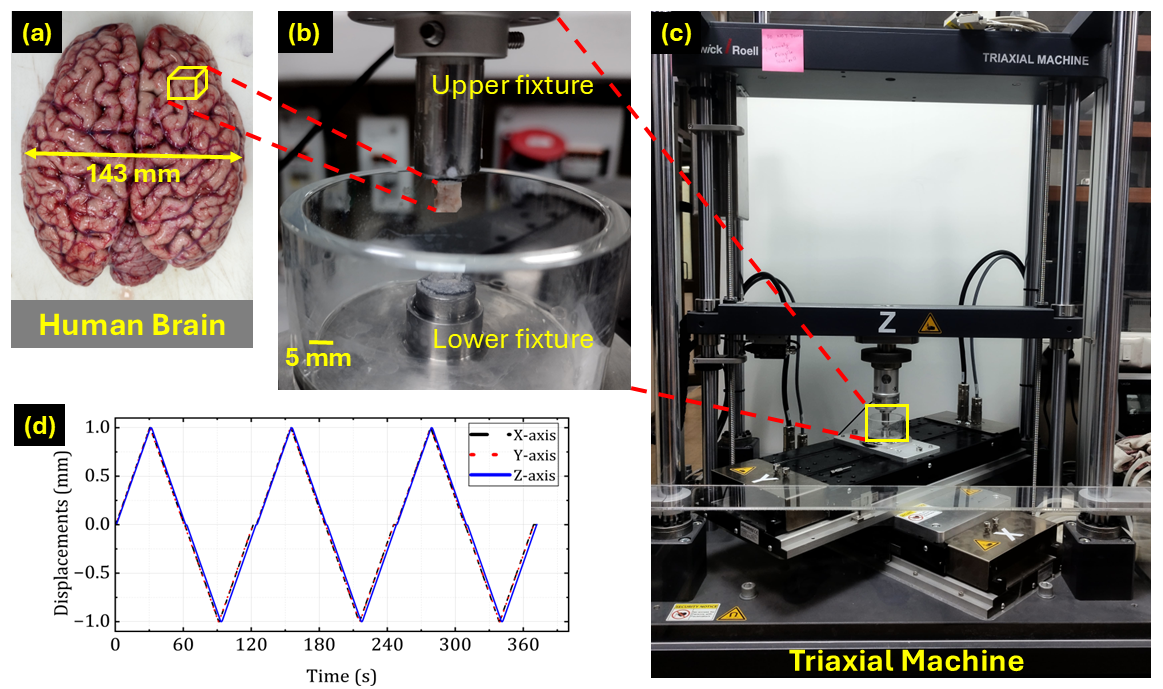}
    \caption{ Experimental setup of triaxial mechanical characterization of brain tissues: (a) whole human brain taken out of cranial vault; (b) a 5 mm cubic size specimen placed on upper holder of the machine; (c) triaxial machine; (d) displacement loading profile of all three directions.}
    \label{fig:Exp_setup}
\end{figure}

We utilized a 5 kN triaxial testing machine (Zwick/Roell, Germany) equipped with a 3-axis load cell (±10 N capacity). The prepared specimens were affixed to the upper fixture of the testing machine using cyanoacrylate adhesive (Fig. \ref{fig:Exp_setup}b–c), with fine-grit sandpaper applied between the specimen and both fixtures to increase the effective bonding area. After securing the upper fixture to the machine, it was moved downward along with the specimen until contact was established with the lower fixture, as indicated by a z-direction force of 5 mN. The specimen was then hydrated with normal saline spray and allowed to rest for 60 s to relax any residual prestresses induced during mounting.

All experiments were conducted at room temperature. Multiaxial hyperelastic behavior (tension–compression combined with shear) was first characterized under quasi-static loading at a rate of 2 mm/min. Two preconditioning cycles were performed prior to the main loading cycle to ensure repeatable behavior and allow the specimen to settle within the fixture. Each cycle consisted of tensile loading up to 20\% strain (+1 mm displacement) followed by unloading, and subsequent compressive loading up to 20\% strain (-1 mm displacement) followed by unloading (see Table \ref{protocol}). Cyclic shear loading–unloading was applied simultaneously with the tension–compression loading throughout each cycle (Fig. \ref{fig:Exp_setup}d).

\definecolor{Gray}{rgb}{0.501,0.501,0.501}
\begin{table}
\centering
\caption{Sequence of testing protocols}
\label{protocol}
\begin{tblr}{
  row{1} = {c},
  row{2} = {c},
  cell{1}{1} = {r=2}{},
  cell{1}{2} = {c=3}{},
  cell{3}{2} = {c},
  cell{3}{3} = {c},
  cell{3}{4} = {c},
  cell{4}{2} = {c},
  cell{4}{3} = {c},
  cell{4}{4} = {c},
  cell{5}{2} = {c},
  cell{5}{3} = {c},
  cell{5}{4} = {c},
  cell{6}{2} = {c},
  cell{6}{3} = {c},
  cell{6}{4} = {c},
  hline{1,3,7} = {-}{},
  hline{2} = {2-4}{},
  hline{4,6} = {2-4}{dashed,Gray},
  hline{5} = {-}{dashed,Gray},
}
{Event of\\each cycle } & Strains and displacements at the end of the event &                                          &                                           \\
                        & X-axis                                        & Y-axis                                   & Z-axis                                    \\
Positive Loading        & {$\gamma_x= +0.2$\\$(\Delta x= +1 mm)$}      & {$\gamma_y= +0.2$\\$(\Delta y= +1 mm)$} & {$\lambda_z= 1.2$\\$(\Delta z= +1 mm)$} \\
Positive unloading      & {$\gamma_x= 0.0$\\$(\Delta x= 0 mm)$}         & {$\gamma_y= 0.0$\\$(\Delta y= 0 mm)$}    & {$\lambda_z= 1.0$\\$(\Delta z= 0 mm)$}    \\
Negative Loading        & {$\gamma_x= -0.2$\\$(\Delta x= -1 mm)$}      & {$\gamma_y= -0.2$\\$(\Delta y= -1 mm)$} & {$\lambda_z= 0.8$\\$(\Delta z= -1 mm)$} \\
Negative unloading      & {$\gamma_x= 0.0$\\$(\Delta x= 0 mm)$}         & {$\gamma_y= 0.0$\\$(\Delta y= 0 mm)$}    & {$\lambda_z= 1.0$\\$(\Delta z= 0 mm)$}    
\end{tblr}
\end{table}

\subsection{Experimental data preprocessing}
In this study, we performed multiaxial mechanical loading experiments on different regions spanning the entire human brain. We applied incremental displacements $\Delta x$, $\Delta y$ and $\Delta z$, and recorded the corresponding reaction forces, $f_x$, $f_y$ and $f_z$, using a triaxial load cell along the X-, Y-, and Z-axes, respectively. Prior to any data analysis, a low-pass filter was applied to the entire dataset to remove noise. 
We performed three cycles, each comprising loading and unloading, along all three orthogonal directions. Data from the first two cycles were treated as preconditioning, while data from the third cycle were used for further analysis. Since the focus of the current study was to estimate the hyperelastic constitutive parameters, we neglected hysteresis and calculated the average response from the loading and unloading curves for each loading mode using resampling and interpolation \cite{budday2017mechanical}. This averaged curve, for both the positive and negative parts of the cycle for each loading mode, was used to estimate the constitutive parameters of a two-term Ogden hyperelastic model.

\subsection{Continuum framework}
\subsubsection{Kinematics}
Consider a body $\mathcal{B}$ occupying a part of space, whose reference configuration transforms to a deformed configuration under external forces. An arbitrary material point at position $\mathbf{X}$ in the reference configuration maps to position $\mathbf{x}$ in the deformed configuration via a one-to-one mapping $\mathbf{x}=\mathcal{X}(\mathbf{X},t)$. To quantify the motion or deformation, the deformation gradient can be written as:
\begin{equation}
    \mathbf{F}=\boldsymbol{\nabla}_{\boldsymbol{X}}\mathcal{X}=\frac{\partial \mathbf{x}}{\partial \mathbf{X}}
\end{equation}
The deformation gradient tensor can be used to define the right Cauchy-Green deformation tensor $\mathbf{C}=\mathbf{F}^T \mathbf{F}$. 

\subsubsection{Balance laws}
Consider an arbitrary region $\mathcal{R}$ of the reference configuration $\Omega_R$, with $\textbf{n}_R$ as the outward unit normal on its boundary $\partial \mathcal{R}$. The governing balance laws are outlined as follows:

\begin{enumerate}
    \item Following Cauchy's stress principle, surface traction ($\textbf{t}_R^{(\textbf{n})}$) on the boundary $\partial \mathcal{R}$ within reference configuration $\Omega_R$ can be linked to the first Piola-Kirchhoff stress tensor ($\textbf{P}_R$) by the relation:
    \begin{equation}
        \textbf{t}_R^{(\textbf{n})} = \textbf{P}_R \textbf{n}_R
        \label{B1}
    \end{equation}
    \item Conservation of linear momentum yields the macroscopic equilibrium condition as:
    \begin{equation}
        \nabla \cdot \textbf{P}_R = \textbf{0}
        \label{B2}
    \end{equation}
    where the body forces are considered zero due to the neglect of inertial effects.
    \item Conservation of angular momentum yields the symmetric property of the stress tensor as:
    \begin{equation}
        \textbf{P}_R \textbf{F}^T = \textbf{F} \textbf{P}_R^T
        \label{B3}
    \end{equation}
\end{enumerate}
For the boundary value problem formulation, Eqs. \eqref{B1} - \eqref{B3} must be coupled with the constitutive relations, material model, and boundary conditions.

\subsubsection{Constitutive relations}
Quasi-static mechanical experiments neglect inertial effects and temperature fluctuations. The mechanical energy principle states that the rate of change of the total mechanical energy for any arbitrary part is equal to the total mechanical power due to externally applied loads. Mathematically, it can be expressed as:
\begin{equation}
    \frac{d}{dt}\left[\int_{\mathfrak{R}}\frac{1}{2}\mathbf{\dot{x}}:\mathbf{\dot{x}}\,dm+\int_{\mathfrak{R}}W(\mathbf{X},t)\,dV\right]=\int_{\partial\mathfrak{R}}\mathbf{t}^{(n)}:\mathbf{\dot{x}}\,da
\end{equation}
where $\mathbf{\dot{x}}$ is the velocity of any arbitrary particle with respect to the reference configuration; $W(\mathbf{X},t)$ is strain energy density per unit reference area; no body forces considered; $\mathbf{t}^{(n)}$ is traction force of boundary $\partial\mathfrak{R}$ computed in the current configuration $\Omega$.

On simplification by using balance laws (Eqs. \eqref{B1} - \eqref{B3}) we get a relation:
\begin{equation}
    \dot{W}(\mathbf{X},t) = \mathbf{P}_R : \mathbf{\dot{F}}
    \label{B6}
\end{equation}
As the material is modeled as hyperelastic, the stress state depends only on the current deformation state and is mathematically expressed as:
\begin{equation}
    W(\mathbf{X},t) = W( \mathbf{F} (\mathbf{X},t),\mathbf{X})
\end{equation}
Therefore, the rate of change of the strain energy function can also be expressed as: 
\begin{equation}
    \dot{W}(\mathbf{X},t) =\frac{\partial W}{\partial \mathbf{F}}:\mathbf{\dot{F}}
    \label{B8}
\end{equation}
On combining (Eqs \eqref{B6} - \eqref{B8}) yields an indentity:
\begin{equation}
    \left[\mathbf{P}_R - \frac{\partial W}{\partial \mathbf{F}}\right]:\mathbf{\dot{F}} = \mathbf{0}  \,\,\,\,\,\,\forall \,\,\,\,\mathbf{\dot{F}}
\end{equation}
Hence, for all admissible deformation rates $\mathbf{\dot{F}}$, the energy balance principle combined with constitutive assumptions yields the hyperelastic constitutive relation:
\begin{equation}
    \mathbf{P}_R = \frac{\partial W(\mathbf{F})}{\partial \mathbf{F}}
    \label{1st pk stress}
\end{equation}

\subsubsection{Hyperelastic material model: two-term Ogden model}

The stress response requires a specific functional form for the strain energy density function to appropriately model the material behavior. Since this study focuses on the hyperelastic response of brain tissue, we neglect its viscous-dissipative effects, such that the stress response depends only on the current deformation state. A traditional technique is to split the strain energy density function into isochoric and volumetric parts, based on the assumption that volume change and shape distortion are governed by completely different physics.
\begin{equation}
    W(\mathbf{F}) = W_{vol}(J) + W_{iso}(\bar{\mathbf{F}})
\end{equation}
The Ogden model is a widely employed constitutive model in soft tissue modeling. It uses principal stretches rather than strain invariants, which allows it to capture large nonlinear deformation behavior accurately \cite{lohr2022introduction}. Previous studies have also demonstrated its importance \cite{budday2017mechanical, budday2020fifty, hinrichsen2023inverse}. The Ogden strain energy model \cite{ogdenmodel} for the isochoric part: 
\begin{equation}
    W_{iso} = \sum_{i=1}^{N} \frac{2\mu_i}{\alpha_i^2} \left( \bar{\lambda}_1^{\alpha_i} + \bar{\lambda}_2^{\alpha_i} + \bar{\lambda}_3^{\alpha_i} - 3 \right)
\end{equation}
where $\mu_i$ is the shear modulus, $\alpha_i$ is the nonlinearity parameter, and the isochoric part of the principal stretches is 
\begin{equation}
    \bar{\lambda}_i = J^{-1/3} \lambda_i
\end{equation}
We have chosen the two-term Ogden model because it yielded better results when fitting the FEM model to the multiaxial experimental data \cite{lohr2022introduction}. It is also capable of capturing the noticeable tension-compression asymmetry behavior observed in these multiaxial experiments.
For the volumetric part of the strain energy density function, we choose a formulation \cite{simo1985variational}:
\begin{equation}
    W_{vol} = \frac{\kappa}{2}(J-1)^2
\end{equation}
where $\kappa$ is the bulk modulus measuring resistance to volume change, and is calculated by the relation:
\begin{equation}
    \kappa = \mu \frac{2(1+\nu)}{3(1-2\nu)}
    \label{B15}
\end{equation}
where $\nu$ is the initial Poisson's ratio obtained from the linear elastic regime. Since the experimental dataset does not include volumetric deformation measurements, direct identification of $\kappa$ from data is not feasible. Hence, Eq \eqref{B15} is borrowed from linear elasticity theory for the nonlinear hyperelastic regime as an approximation. Though $\nu$ measures compressibility with $\lim_{\nu \to 0.5}\kappa = \infty$ as its extreme limit, in the finite deformation regime, it does not automatically mean incompressible behaviour \cite{voyiadjis2018hyperelastic}. We consider Poisson's ratio as a constant, as it is often used for parameter estimation of brain tissue \cite{shafieian2009changes,macmanus2018mechanical,pierrat2018indentation,hosseini2019compressible,hinrichsen2023inverse}.

Brain tissue is commonly assumed to behave as a nearly incompressible material \cite{budday2017mechanical,feng2017characterizing}. In this work, a compressible two-term Ogden model is employed with the bulk modulus derived by a fixed Poisson's ratio $\nu =0.49$ through the given relation Eq \eqref{B15}, consistent with the nearly incompressible assumption. This choice of $\nu$ is further supported by a work which demonstrates that the parameter sets obtained with $\nu = \{0.45, 0.49\}$ both replicate experimental data with comparable accuracy while recommending $\nu = 0.49$ as the more suitable value for brain tissue \cite{hinrichsen2023inverse}. The four constitutive parameters ($\mu_1, \mu_2, \alpha_1, \text{and} \, \alpha_2$) are required to be estimated through differentiable inverse finite element analysis. 

\subsubsection{Boundary value problem formulation}

The strong form of the governing differential equation Eq. \eqref{B2} can be reformulated to the weak form by a kinematically admissible virtual displacement field and integrating over the reference domain.
\begin{equation}
    \int_{\Omega_R} \mathbf{P}_R : \nabla (\delta \mathbf{u})\,\, dV = \int_{\delta \Omega_R} \mathbf{t}_R^{(\mathbf{n})} \cdot \delta \mathbf{u} \, \, dA \, \, \, \,  \, \, \,   \forall \, \, \, \, \, \, \delta \mathbf{u} \in \mathcal{V}_0
\end{equation}
We used the finite element method (FEM) for discretization and to solve the formulation. This boundary value problem (BVP) is highly nonlinear due to the nonlinear material constitutive model and boundary conditions. Due to its nonlinearity, we used an iterative scheme based on the Newton-Raphson method to solve the above equation.

\subsection{Differentiable simulation framework}
This section provides an in-depth interpretation of the proposed differentiable framework, \texttt{DiffHYPER}, including its unrolled forward-simulation and inverse-problem pipeline. With the help of the JAX framework \cite{bradbury2018jax} and the differentiable FEM library JAX-FEM \cite{xue2023jax}, this framework enables the automatic computation of gradients and the Jacobian matrix for the forward simulation. For the inverse problem, customized differentiation rules are introduced to allow AD to propagate gradients through time-dependent states without manual derivations. 

\subsubsection{Unrolled forward simulation}

Classical FEM implementations require the user to provide a closed-form analytical expression for the first Piola-Kirchhoff stress tensor $\mathbf{P}_R$. In contrast, JAX-FEM exploits the AD framework of JAX to evaluate Eq. \eqref{1st pk stress} algorithmically, bypassing the need for explicit manual derivation of the constitutive relation.

\begin{figure}
    \centering
    \includegraphics[width=\linewidth]{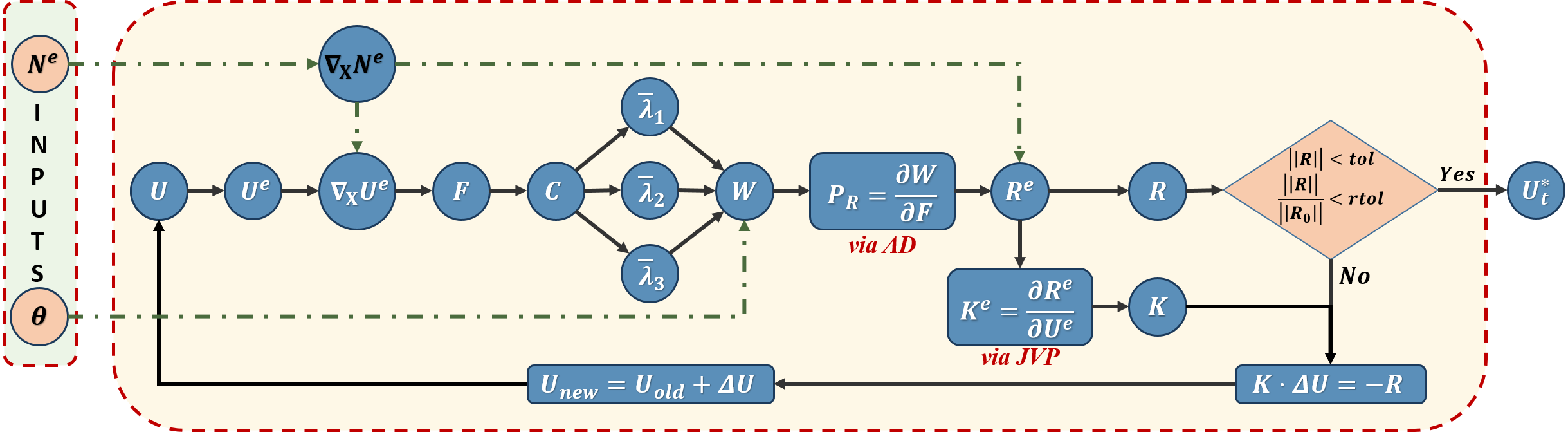}
    \caption{Unrolled forward simulation of the differentiable simulation framework \texttt{DiffHYPER} represented as a computational graph}
    \label{unroll frwd sim}
\end{figure}

For a single finite element $\Omega^e_R \subset \Omega_R$, the elemental stiffness matrix $\mathbf{K}^e$ is given by:
\begin{equation}
    \mathbf{K}^e(\mathbf{U}^e) = \int_{\Omega^e_R} (\nabla_\mathbf{X} \mathbf{N}^e)^T:\mathbb{C}(\mathbf{F}):(\nabla_\mathbf{X} \mathbf{N}^e) \, \, d\Omega^e_R
\end{equation}
where $\mathbf{U}^e$ is elemental nodal displacement vector, $\mathbf{N}^e$ is shape function matrix of element $e$, and $\mathbb{C}$ is the fourth order tangent moduli tensor. In terms of FEM implementation, it requires explicitly computing every entry of this element stiffness matrix. Instead, the JAX-FEM workflow first operates on the weak form and computes the elemental residual vector $\mathbf{R}^e$, given by:
\begin{equation}
    \mathbf{R}^e(\mathbf{U}^e) = \int_{\Omega_R^e} \mathbf{P}_R(\mathbf{F}) : \nabla_{\mathbf{X}} \mathbf{N}^e \, d\Omega_R^e - \int_{\Omega_R^e} \mathbf{b} \cdot \mathbf{N}^e \, d\Omega_R^e - \int_{\Gamma_N^e} \mathbf{t} \cdot \mathbf{N}^e \, d\Gamma^e
 \end{equation}
 where $\mathbf{b}$ is body force vector per unit reference volume and $\mathbf{t}$ is the prescribed traction on Neumann boundary $\Gamma_N^e$. Now to obtain $\mathbf{K}^e$ we simply compute the Jacobian matrix 
 \begin{equation}
     \mathbf{K}^e = \frac{\partial \mathbf{R}^e}{\partial \mathbf{U}^e}
     \label{elestiffmat}
 \end{equation}
To compute this matrix, JAX-FEM employs forward-mode automatic differentiation by using the \texttt{jax.jacfwd} operator. The ultimate goal of FEM is to find nodal displacements $\mathbf{U}$ such that the global residual vector $\mathbf{R}$ becomes zero:
\begin{equation}
    \mathbf{R}(\mathbf{U},\boldsymbol{\theta}) = \mathbf{0}
\end{equation}
where $\boldsymbol{\theta}$ is the input material parameter vector. On linearizing the above equation, we get:
\begin{equation}
    \mathbf{K}\Delta \mathbf{U} = -\mathbf{R}
\end{equation}
where $\mathbf{K}$ is the global stiffness matrix and $\Delta \mathbf{U}$ is the incremental global nodal displacement vector, which updates the previous nodal displacement vector by adding to it. This process of Newton's iteration and update is repeated until the residual vector meets user-defined convergence criteria, yielding the final converged solution, as illustrated in the computational graph in Fig \ref{unroll frwd sim}. 

\begin{figure}
    \centering
    \includegraphics[width=1\linewidth]{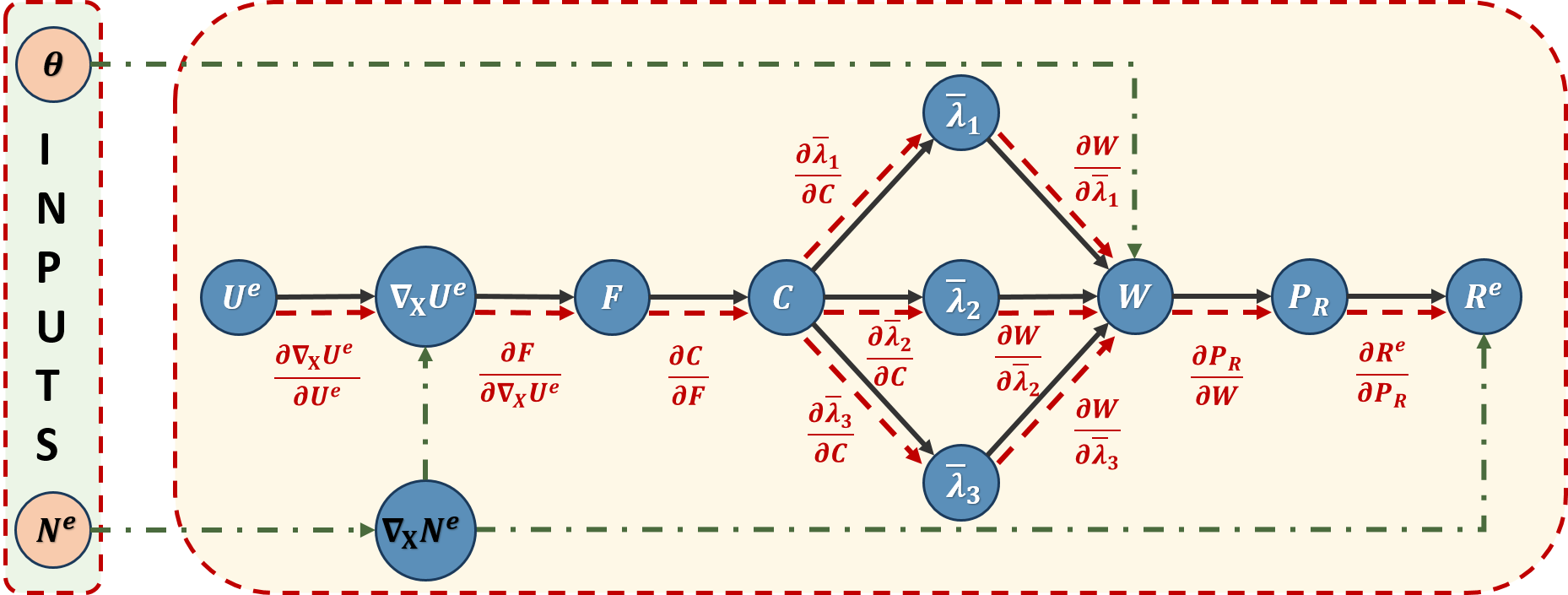}
    \caption{Computation of the stiffness matrix as a Jacobian-vector product (JVP) represented as a computational graph.}
    \label{jvpstiffmatrix}
\end{figure}

\paragraph{Automatic differentiation and Jacobian computation}
In \texttt{DiffHYPER}, we eliminate the need for complex derivation by the automatic differentiation capabilities of JAX, which thereby enables automatic Jacobian computation with the help of JAX-FEM. Consider a function $f:\mathbb{R}^N \to \mathbb{R}^M$ composed of a chain of differentiable elementary operations $ \mathscr{P}_1, \mathscr{P}_2,..., \mathscr{P}_{n-1}, \mathscr{P}_n$:
\begin{equation}
    \mathbf{y} =  {f}(\mathbf{x}) =  \mathscr{P}_n \circ  \mathscr{P}_{n-1} \circ \cdots \circ  \mathscr{P}_2 \circ  \mathscr{P}_1(\mathbf{x}),
\end{equation}
where $\mathbf{x} \in \mathbb{R}^N$ and $\mathbf{y} \in \mathbb{R}^M$ are the input and output vectors, respectively and $ \pmb{z}_i=\mathscr{P}_i(\pmb{z}_{i-1})$ denotes the intermediate state variables with $ \pmb{z}_0=\mathbf{x}$ and $\pmb{z}_n=\mathbf{y}$. The Jacobian matrix $\mathcal{J}_f \in \mathbb{R}^{M\times N}$ is computed via the chain rule as:
\begin{equation}
    \mathcal{J}_f = \frac{\partial \mathscr{P}_n}{\partial \pmb{z}_{n-1}} \frac{\partial \mathscr{P}_{n-1}}{\partial \pmb{z}_{n-2}} \cdots \frac{\partial \mathscr{P}_2}{\partial \pmb{z}_1} \frac{\partial \mathscr{P}_1}{\partial \mathbf{x}}
    \label{jacobianchainrule}
\end{equation}
Rather than computing each term in Eq. \eqref{jacobianchainrule} explicitly and multiplying them together, which is computationally excessive, AD first converts the function $f$ into a computational graph \cite{griewank2008evalAD}. Each elementary operation of the computational graph has a known, closed-form derivative. AD then uses a seed vector to propagate along this computational graph and accumulate the derivative of each node to form $\mathcal{J}_f$, without ever explicitly forming the full product in Eq. \eqref{jacobianchainrule}. Depending on the direction of derivative flow, this yields either forward-mode AD (input-to-output) or reverse-mode AD (output-to-input).
In forward-mode AD, a seed vector $\boldsymbol{v}_s \in \mathbb{R}^N$ is introduced, and the tangent is propagated forward through the computational graph in a sequential order:
\begin{equation}
    \frac{\partial \mathscr{P}_1}{\partial \mathbf{x}} \to \frac{\partial \mathscr{P}_2}{\partial \pmb{z}_{1}} \to ...\to\frac{\partial \mathscr{P}_n}{\partial \pmb{z}_{n-1}}
\end{equation}
At each node, the tangent of the intermediate variable $\pmb{z}_i$ is updated via:
\begin{equation}
    \dot{\pmb{z}}_i = \frac{\partial \mathscr{P}_i}{\partial \pmb{z}_{i-1}} \dot{\pmb{z}}_{i-1}
\end{equation}
where $\dot{\pmb{z}}_i$ denotes the tangent of the intermediate variable ${\pmb{z}}_i$, with the initialization $\dot{\pmb{z}}_0 = \boldsymbol{v}_s $. This results in a Jacobian-vector product (JVP) and can be interpreted as a directional derivative along the seed vector direction $\boldsymbol{v}_s$. The complete Jacobian matrix $\mathcal{J}_f \in \mathbb{R}^{M\times N}$ is assembled column-by-column by taking $\boldsymbol{v}_s$ to be each standard basis vector $\pmb{e}_j \in \mathbb{R}^N$ successively. For the j-th basis direction:
\begin{equation}
    \mathcal{J}_{f(:,j)} = D f(\mathbf{x})[\pmb{e}_j]=\mathcal{J}_{f}\pmb{e}_j
\end{equation}
which extracts the j-th column of $\mathcal{J}_{f}$. Repeating this for all N basis directions and stacking the results yields the complete Jacobian:
\begin{equation}
    \mathcal{J}_{f} = \Big[ Df(\mathbf{x})[\pmb{e}_1] \;, Df(\mathbf{x})[\pmb{e}_2] \;, \cdots \;, Df(\mathbf{x})[\pmb{e}_N] \Big]
\end{equation}
In \texttt{DiffHYPER}, the forward-mode AD is used in computing the elemental stiffness matrix from Eq. \eqref{elestiffmat} in the unrolled forward simulation, also shown as a computational graph in Fig \ref{jvpstiffmatrix}. Also, reverse-mode AD is used to compute gradients in the inverse problem, which will be discussed in Subsection \ref{implicitdiff}. Thus, the full Jacobian matrix is obtained from N forward propagations. In JAX, this is implemented via the \texttt{jax.jacfwd} operator, which executes all N JVPs simultaneously in a single vectorized call using JAX's \texttt{vmap} operator, batching the forward passes across all N basis directions in parallel, and making the assembly of the complete Jacobian computationally efficient on both CPU and GPU hardware.

\subsection{Inverse problem framework}
The characterization of region-specific brain tissue mechanics relies on the estimation of material parameters. This requires formulating an inverse problem based on a forward model implementation.  Inverse FEM problems are generally modeled as an optimization problem constrained by the discretized governing partial differential equations (PDEs) \cite{rees2010optimal}:
\begin{equation}
\begin{array}{ll}
\displaystyle\min_{\boldsymbol{U} \in \mathbb{R}^N,\, \boldsymbol{\theta} \in \mathbb{R}^M} & \mathcal{L}_f(\boldsymbol{U}(\boldsymbol{\theta}), \boldsymbol{\theta}) \\[10pt]
\text{s.t.} & \boldsymbol{R}(\boldsymbol{U}(\boldsymbol{\theta}), \boldsymbol{\theta}) = \boldsymbol{0},
\end{array}
\label{objminprob}
\end{equation}
where $\boldsymbol{U}$ is global displacement vector, $\mathcal{L}_f$ is the objective loss function and $\boldsymbol{\theta}$ is the material parameter vector. The constraint function is the global residual function that represents a discretized PDE and imposes Dirichlet boundary conditions. Eliminating the constrained state gives a reduced unconstrained functional form:
\begin{equation}
    \hat{\mathcal{L}}(\boldsymbol{\theta}) = \mathcal{L}_f(\boldsymbol{U}(\boldsymbol{\theta}), \boldsymbol{\theta})
    \label{reducedconstraint}
\end{equation}
Here, we solve this inverse problem using the discretize-then-optimize approach. In the \texttt{DiffHYPER} framework, instead of computing gradients (derivatives of $\mathcal{L}_f$ with respect to $\boldsymbol{\theta}$) analytically or by finite differences, we use reverse-mode AD and customized VJP rules for faster computation of the inverse problem. 

\subsubsection{Implicit differentiation}
\label{implicitdiff}
The naive differentiation via reverse-mode AD to compute gradients could have worked by differentiating through the solver's Newton iterations. However, this approach incurs higher memory costs because it requires storing variables at each iteration, which becomes expensive as the problem's degree of freedom increases. Instead of differentiating through all Newton iterations, we use the implicit function theorem and differentiate through the converged equilibrium condition. At a converged solution of Newton's iteration, we can write:
\begin{equation}
    \boldsymbol{R}(\boldsymbol{U}(\boldsymbol{\theta}), \boldsymbol{\theta}) = \boldsymbol{0}
\end{equation}
Differentiating with respect to $\boldsymbol{\theta}$ and applying the chain rule gives the sensitivity equation:
\begin{equation}
    \frac{d\boldsymbol{R}}{d\boldsymbol{\theta}} = \frac{\partial \boldsymbol{R}}{\partial \boldsymbol{\theta}} + \frac{\partial \boldsymbol{R}}{\partial \boldsymbol{U}} \frac{d\boldsymbol{U}}{d\boldsymbol{\theta}} = \boldsymbol{0}
    \implies \frac{d\boldsymbol{U}}{d\boldsymbol{\theta}}= - \boldsymbol{K}^{-1}\frac{\partial \boldsymbol{R}}{\partial \boldsymbol{\theta}}
    \label{converdiff}
\end{equation}
On substituting Eq. \eqref{converdiff} into the total derivative of the reduced functional Eq. \eqref{reducedconstraint}, we have:
\begin{equation}
    \frac{d\boldsymbol{\hat{\mathcal{L}}}}{d\boldsymbol{\theta}} = \frac{\partial \mathcal{L}_f}{\partial \boldsymbol{\theta}} + \frac{\partial \mathcal{L}_f}{\partial \boldsymbol{U}} \frac{d\boldsymbol{U}}{d\boldsymbol{\theta}} = \frac{\partial \mathcal{L}_f}{\partial \boldsymbol{\theta}} - \frac{\partial \mathcal{L}_f}{\partial \boldsymbol{U}} \boldsymbol{K}^{-1}\frac{\partial \boldsymbol{R}}{\partial \boldsymbol{\theta}}
    \label{totlossderivative}
\end{equation}
The product in Eq. \eqref{totlossderivative} can be associated in two ways: the tangent sensitivity evaluated $ \boldsymbol{K}^{-1}\frac{\partial \boldsymbol{R}}{\partial \boldsymbol{\theta}}$ first and it will cost M linear solves. The adjoint method computes the left product first by introducing $\boldsymbol{\lambda} \in \mathbb{R}^N$ defined as:
\begin{equation}
    \boldsymbol{K}^T \boldsymbol{\lambda} = \left(\frac{\partial \mathcal{L}_f}{\partial \boldsymbol{U}}\right)^T
    \label{adjointvec}
\end{equation}
Hence, the total derivative becomes:
\begin{equation}
    \frac{d\boldsymbol{\hat{\mathcal{L}}}}{d\boldsymbol{\theta}} = \frac{\partial \mathcal{L}_f}{\partial \boldsymbol{\theta}} - \boldsymbol{\lambda}^T \frac{\partial \boldsymbol{R}}{\partial \boldsymbol{\theta}}
\end{equation}
As $\mathcal{L}_f$ is scalar, the right-hand side of Eq. \eqref{adjointvec} is a single vector, and it can be computed in one linear solve. As the FEM simulation performed was quasi-static in nature and multi-time step loading was applied to the BVP, the loss gradient must be summed over load steps as:
\begin{equation}
    \frac{d\boldsymbol{\hat{\mathcal{L}}}}{d\boldsymbol{\theta}} = \frac{\partial \mathcal{L}_f}{\partial \boldsymbol{\theta}} - \sum_{t=1}^n \boldsymbol{\lambda}^T_{t} \frac{\partial \boldsymbol{R}_t}{\partial \boldsymbol{\theta}}
    \label{totlossderivative2}
\end{equation}
where $\boldsymbol{\lambda}_{t}$ is per step adjoint vector and $\boldsymbol{R}_t$ is residual vector per load step.

The adjoint relations Eqs \eqref{adjointvec} - \eqref{totlossderivative2} are introduced into the AD system as a custom vector-Jacobian product (VJP) attached to the implicit solver map $(\boldsymbol{\theta}\mapsto \boldsymbol{U}^*)$. Registering a custom VJP rule tells the differentiation engine not to trace through the iterative solver; instead, it uses Eqs \eqref{adjointvec} - \eqref{totlossderivative2} to compute the gradients. The forward part of Newton's solver stores the global stiffness matrix $\boldsymbol{K}$ only from the converged state. This reuses the JVP computation in forward simulation. In the reverse process, firstly we receive the upstream cotangent $\pmb{\bar{v}} = \frac{\partial \mathcal{L}_f}{\partial \boldsymbol{U}^*}$, which is exactly the right-hand side of the adjoint equation Eq \eqref{adjointvec} and will be used to solve the adjoint system Eq. \eqref{adjointvec} for lagrange multiplier $\boldsymbol{\lambda}$. At the end, VJP computes the product $\boldsymbol{\lambda}^T \frac{\partial \boldsymbol{R}}{\partial \boldsymbol{\theta}}$, which will give a length M row vector directly in one reverse pass by applying the transposed Jacobian to the seed $\boldsymbol{\lambda}$. 

\begin{figure}
    \centering
    \includegraphics[width=\linewidth]{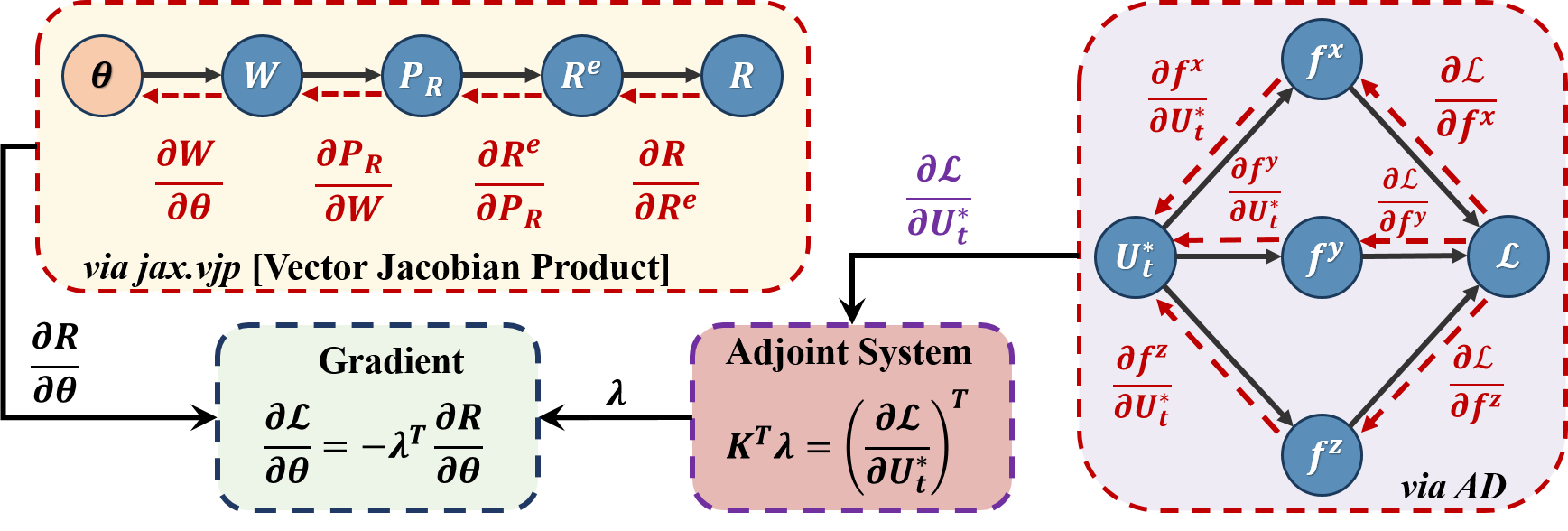}
    \caption{Illustration describing loss gradient computation for solving the inverse problem in \texttt{DiffHYPER} framework using Automatic differentiation and implicit differentiation.}
    \label{implicit gradients}
\end{figure}

In reverse-mode AD, a seed cotangent $\boldsymbol{w}_s \in \mathbb{R}^M$ is introduced, and the cotangent is propagated backward through the computational graph in a sequential order:
\begin{equation}
    \left(\frac{\partial \mathscr{P}_n}{\partial \pmb{z}_{n-1}}\right)^T \to  \left(\frac{\partial \mathscr{P}_{n-1}}{\partial \pmb{z}_{n-2}}\right)^T \to \cdots \to \left(\frac{\partial \mathscr{P}_1}{\partial \mathbf{x}}\right)^T
\end{equation}
At each node, the adjoint (cotangent) of the intermediate variable $\pmb{{z}}_i$ is updated by the transpose of the local Jacobian as:
\begin{equation}
    \bar{\pmb{z}}_{i-1} = \left(\frac{\partial \mathscr{P}_i}{\partial \pmb{z}_{i-1}}\right)^T \bar{\pmb{z}}_{i}
    \label{cotangent}
\end{equation}
where $\bar{\pmb{z}}_i$ denotes the cotangent of the intermediate variable ${\pmb{z}}_i$, with the initialization $\bar{\pmb{z}}_n = \boldsymbol{w}_s $. This results in the Vector-Jacobian product (VJP). Reverse mode does not need to build $\mathcal{J}_f$. For any fixed seed $\boldsymbol{w}_s \in \mathbb{R}^M$, one backward sweep through Eq \eqref{cotangent} computes $\mathcal{J}_f^T \boldsymbol{w}_s \in \mathbb{R}^N$ directly; the full Jacobian matrix is never formed. In the inverse problem, the Lagrange multiplier $\boldsymbol{\lambda}$ obtained by solving the adjoint Eq \eqref{adjointvec} serves directly as the reverse-mode seed $\boldsymbol{w}_s$, so a single backward propagation through the constitutive chain delivers $\boldsymbol{\lambda}^T \frac{\partial \boldsymbol{R}}{\partial \boldsymbol{\theta}}$ without forming the full Jacobian. In the \texttt{DiffHYPER} framework, the custom VJP rule is implemented by the algorithm $\texttt{implicit} \, -\, \texttt{vjp}$. It replaces naive differentiation through the Newton solver and handles the implicit dependence of $\boldsymbol{U}^*$ on $\boldsymbol{\theta}$ through the equilibrium constraint. It reuses the global stiffness matrix at the converged solution $\boldsymbol{U}^*$ and uses it to solve the adjoint system Eq. \eqref{adjointvec} and yields the  Lagrange multiplier. Then the main algorithm calls \texttt{jax.vjp} and hands $\boldsymbol{\lambda}$ as a seed and runs the cotangent backward sweep through the constitutive chain via the per-node update rule and returns $\boldsymbol{\lambda}^T \frac{\partial \boldsymbol{R}}{\partial \boldsymbol{\theta}}$. At the end of this main algorithm, we obtain the loss gradient with respect to the material parameters via Eq \eqref{totlossderivative2}, also illustrated in Fig \ref{implicit gradients}.

\subsubsection{The Inverse workflow}
\begin{figure}
    \centering
    \includegraphics[width=\linewidth]{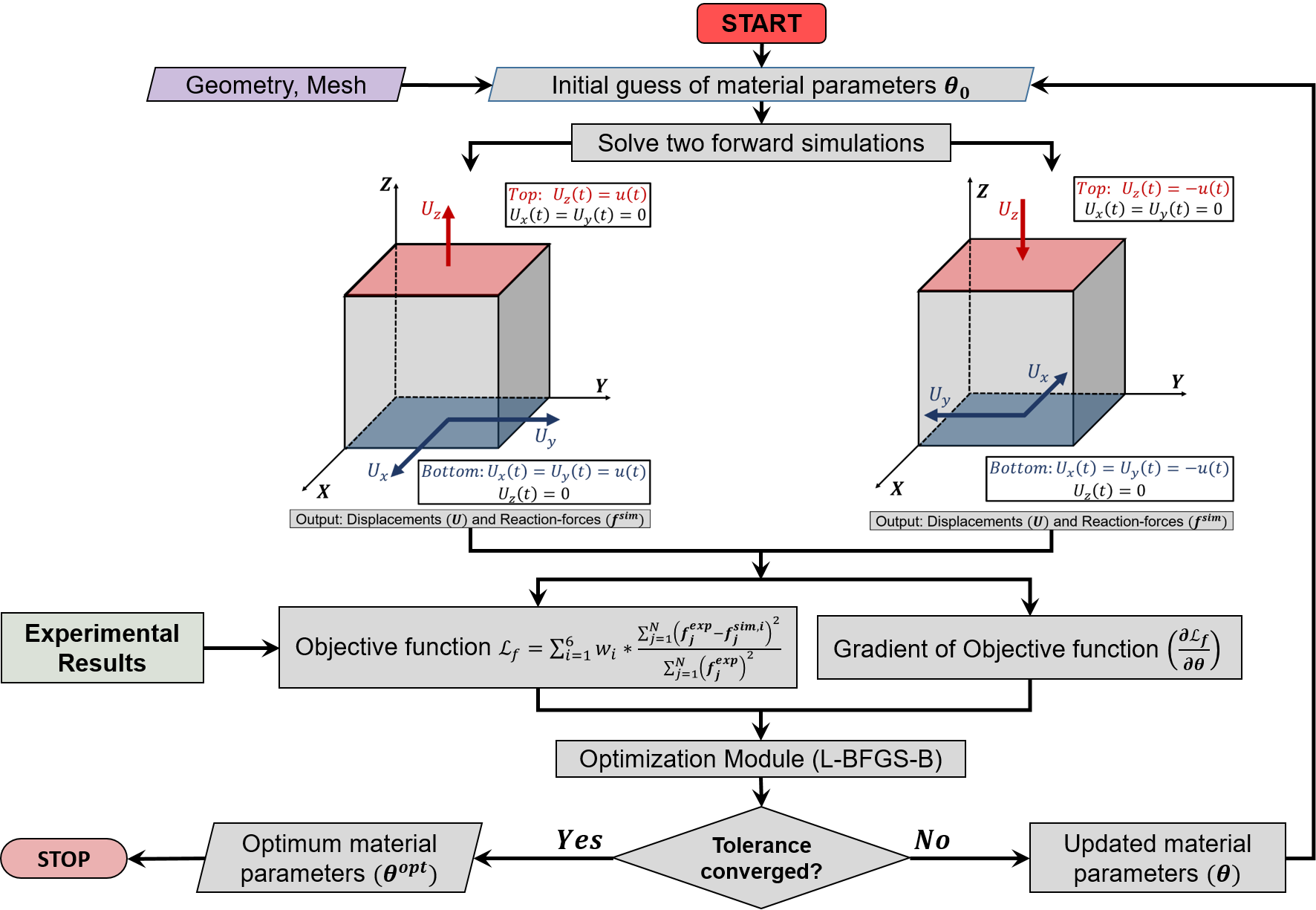}
    \caption{Flowchart of the \texttt{DiffHYPER} pipeline used for material parameter estimation by solving the inverse problem.}
    \label{inverse workflow}
\end{figure}

The goal of this workflow is to calibrate the Ogden model parameters that best describe the mechanical behavior of brain tissue. This process optimizes the fit between FEM simulation results and experimental data, thereby calibrating the material constitutive parameters. To compute the optimal parameter set $\boldsymbol{\theta}^{opt}$, either gradient-free or gradient-based optimization methods could be applied. In this study, we introduced the concept of differentiable simulation within our framework \texttt{DiffHYPER}, enabling the effective use of gradient-based optimization to solve the calibration problem in Ogden hyperelasticity for brain tissue. Fig \ref{inverse workflow} illustrates the complete inverse workflow of our framework. For parameter optimization, we used the built-in Python function \texttt{scipy.optimize.minimize} from the open-source \texttt{SciPy} library \cite{virtanen2020scipy}, which provides a collection of solvers for minimizing the objective function. \texttt{DiffHYPER} executes two GPU-accelerated forward simulations in parallel at each iteration and provides fully automated loss gradients, facilitating efficient gradient-based optimization. In our workflow, optimization iterations are computed on a high-performance GPU, yielding optimized material parameters. In each iteration, it updates the parameters, uses them as inputs to run the two forward simulations, and computes the objective loss. Then the reverse-mode AD and the customized VJP compute the loss gradients. At the end, the objective loss value and the derivatives are returned to the optimizer to update the previous parameters. In the \texttt{DiffHYPER} calibration, we utilized the L-BFGS-B (Limited-memory Broyden–Fletcher–Goldfarb–Shanno with Box constraints) algorithm \cite{nocedal2006numerical}, which supports bound constraints on parameters and is highly efficient for solving large-scale nonlinear minimization problems \cite{byrd1995limited}.

In high-dimensional optimization, when calibrating a multi-parameter physical system, differences in the numerical scales of input parameters can cause gradients to be dominated by higher-magnitude parameters, leading the optimizer to converge poorly and render the computed solution unreliable. To address this problem, we apply a parameter-scaling strategy that accounts for differences in orders of magnitude across input features.

The choice of the objective loss function is crucial in influencing the efficacy of the optimization algorithm. In the \texttt{DiffHYPER} calibration, we incorporated the preprocessed force-displacement data from multiaxial experiments as ground truth, represented as a set of N equally spaced points on the force-displacement curve. In this framework, we performed multiobjective optimization to calibrate a universal parameter set that models different loading modes across multiaxial settings. In total, six losses were computed: one for compression, one for tension, and four for shear-- comprising two each across the x and y axes, with each axis accounting for both positive and negative travel directions as defined in the experimental setup. To quantify the difference between Ogden hyperelasticity simulations and experimental data, the choice of the loss function used can be given by:
\begin{equation}
    \mathcal{L}_i = \frac{\sum_{j=1}^N \left(f^{exp}_j - f^{sim,i}_j \right)^2}{\sum_{j=1}^N \left(f^{exp}_j \right)^2}
\end{equation}
where $f^{exp}_j$ experimental force data at different displacement steps, $f^{sim,i}_j$ simulated force values of the i-th loading condition from \texttt{DiffHYPER} at same displacement steps like experimental data. The normalization in the loss function was introduced to address the small discrepancy in order of magnitude between shear and compression/tension loading modes. To tackle the multiobjective optimization, the weighted approach was taken:
\begin{equation}
    \mathcal{L}_f = \sum_{i=1}^6 w_i * \mathcal{L}_i
\end{equation}
where $w_i$ is the weighting factor assigned to each loss computed from six different loading conditions. In our optimization, the aim will be to minimize the total losses across different loading cases and calibrate a universal parameter set. The calibration scheme was applied individually to experimental data drawn from approximately 115 human brain tissue specimens, spanning the 23 distinct anatomical regions and five human cadavers discussed earlier.

\section{Results}
\subsection{Parametric sensitivity analysis of the forward simulation}
 To characterize the individual role of each Ogden parameter and to interpret how this multiaxial, multimodal mechanical behavior can be uniquely captured by these parameters, a sensitivity study was performed over the forward simulations. Each parameter was systematically perturbed, and the resulting change in peak reaction force was quantified to compute a normalized sensitivity index (S), where a value $S=1$ indicates a proportional response, values $S>1$ indicate a high sensitivity, and values $S<1$ indicate a low sensitivity, with the sign reflecting whether the force increases or decreases with the parameter. Starting with a baseline parameter set $(\alpha_1 = -20, \mu_1 = 0.0002, \alpha_2 = 30, \mu_2 = 0.0001)$, each parameter was perturbed individually while keeping the other three parameters fixed. The resulting reaction forces from the forward simulation were computed for all three axes for the combined loading protocol: positive travel (positive shear in the X- and Y-axes combined with tension in the Z-axis) and negative travel (negative shear in the X- and Y-axes combined with compression in the Z-axis). 

 Sensitivity was calculated using a normalized index $S=\frac{\Delta F/F_{baseline}}{\Delta p/p_{baseline}}$, where $F_{baseline}$ and $p_{baseline}$ denote peak reaction force and Ogden parameters at the baseline set, respectively. This index represents the percentage change in peak reaction force ($\Delta F/F_{baseline}$) per percentage change in the perturbed parameter ($\Delta p/p_{baseline}$). Sensitivities were averaged across both perturbation cases and the two independent shear and axial loading responses within each of the two forward simulations.

The first nonlinearity parameter ($\alpha_1$) was 47 times more sensitive during the negative-travel loading (S=1.88) than the positive-travel loading (S=0.04). IIn contrast, the second nonlinearity parameter ($\alpha_2$) was more sensitive for positive-travel loading  (S=2.74) than for negative-travel loading (S=0.21). Each nonlinearity parameter was therefore almost exclusively active in one of the travel loadings and essentially undetectable in the other. The two shear moduli played a role in scaling stiffness in both the loading directions with a moderate directional bias instead of being symmetric. The first shear modulus ($\mu_1$) showed moderate sensitivity in both loading conditions, with a slight bias towards the negative-travel loading. The second shear modulus ($\mu_2$) also showed similar moderate sensitivity in both loading conditions, with a slight bias towards the positive-travel loading.

\subsection{Sensitivity analysis for inverse problems}

Mathematically, inverse parameter estimation problems are often proposed as a minimization problem of the objective function and are constrained by their governing PDEs. To solve these types of problems, it is essential to compute the gradient of the loss function with respect to the material model parameters, also known as sensitivity. The sensitivity analysis is also essential for gradient-based algorithms to solve minimization or optimization problems. To show the differentiable capabilities of \texttt{DiffHYPER}, we initiated and validated the sensitivity analysis with respect to the Ogden material model parameters through automatic differentiation (AD) and implicit differentiation. Ultimately, this sensitivity analysis helps in automatic model parameter estimation through optimization from experimental data. Due to the involvement of nonlinear constitutive relations in Ogden hyperelasticity, the computation of gradients through analytical expressions is quite non-trivial and tedious. The usual way to compute gradients is via finite differences (FD), an approximation technique for numerical differentiation. The FD method of computing gradients is computationally costly due to the repeated execution of forward simulations. However, \texttt{DiffHYPER} computes derivatives in a single reverse-mode pass via AD, which is much more efficient. Table \ref{tab:ad-fdm-comparison} summarizes sensitivity analysis for all six losses with respect to all Ogden parameters using both AD- and FD-based methods for verification of gradients. Table \ref{tab:ad-fdm-comparison} also shows that the difference in gradient calculation is less than $ 0.05\%$ between the two. This also demonstrates the ability of the \texttt{DiffHYPER} framework to compute accurate gradients using AD for such nonlinear hyperelastic problems. The computational cost of the two methods also differs substantially. For this study, in Table \ref{tab:ad-fdm-comparison}, 16 forward \texttt{DiffHYPER} simulations are required, taking $\sim 550$ seconds on a GPU to compute all FD-based gradients. In contrast, AD-based gradients required only 176 seconds, achieving a $\sim 3 \times$ faster method than the FD method on a GPU. This efficiency in gradient computation will lead to faster optimization of inverse problems.

\begin{table}[htbp]
\centering
\setlength{\tabcolsep}{3pt}
\renewcommand{\arraystretch}{1.05}
\caption{Comparison of AD and FD sensitivity calculations with respect to two-term Ogden material parameters.}
\begin{tabularx}{\textwidth}{
    @{}
    >{\centering\arraybackslash}p{0.06\textwidth}
    >{\raggedright\arraybackslash}X
    @{\hspace{1mm}}
    *{6}{>{\centering\arraybackslash}m{0.12\textwidth}}
    @{}
}
\hline
$\theta_i$
&
\rule[-2mm]{0pt}{10mm}
&
$\displaystyle\frac{\partial \mathcal{L}_1}{\partial \theta_i}$
&
$\displaystyle\frac{\partial \mathcal{L}_2}{\partial \theta_i}$
&
$\displaystyle\frac{\partial \mathcal{L}_3}{\partial \theta_i}$
&
$\displaystyle\frac{\partial \mathcal{L}_4}{\partial \theta_i}$
&
$\displaystyle\frac{\partial \mathcal{L}_5}{\partial \theta_i}$
&
$\displaystyle\frac{\partial \mathcal{L}_6}{\partial \theta_i}$
\\[4mm]

\hline

\multirow{3}{*}{$\alpha_1$}
& AD gradients & $-0.01276$ & $-0.01147$ & $-0.001013$ & $-0.9391$ & $-1.453$ & $-0.02278$
\\ \cline{2-8}
& FD gradients & $-0.01276$ & $-0.01147$ & $-0.001013$ & $-0.9391$ & $-1.453$ & $-0.02278$
\\ \cline{2-8}
& Difference & 0.03\textperthousand & 0.02\textperthousand & 0.01\textperthousand & 0\textperthousand & 0\textperthousand & 0\textperthousand
\\
\hline

\multirow{3}{*}{$\mu_1$}
& AD gradients & $6419.226$ & $6996.687$ & $1059.717$ & $35366.15$ & $54112.40$ & $993.891$
\\ \cline{2-8}
& FD gradients & $6419.221$ & $6996.683$ & $1059.711$ & $35366.22$ & $54112.34$ & $993.889$
\\ \cline{2-8}
& Difference & 0\textperthousand & 0\textperthousand & 0.01\textperthousand & 0\textperthousand & 0\textperthousand & 0\textperthousand
\\
\hline
\multirow{3}{*}{$\alpha_2$}
& AD gradients & $0.3968$ & $0.4516$ & $0.05639$ & $0.07918$ & $0.09863$ & $0.001268$
\\ \cline{2-8}
& FD gradients & $0.3968$ & $0.4516$ & $0.05639$ & $0.07919$ & $0.09862$ & $0.001268$
\\ \cline{2-8}
& Difference & 0\textperthousand & 0\textperthousand & 0\textperthousand & 0.15\textperthousand & 0.07\textperthousand & 0\textperthousand
\\
\hline

\multirow{3}{*}{$\mu_2$}
& AD gradients & $29099.18$ & $33067.58$ & $4336.635$ & $19063.64$ & $26199.32$ & $475.5229$
\\ \cline{2-8}
& FD gradients & $29099.08$ & $33067.50$ & $4336.635$ & $19063.65$ & $26199.63$ & $475.5227$
\\ \cline{2-8}
& Difference & 0\textperthousand & 0\textperthousand & 0\textperthousand & 0\textperthousand & 0.01\textperthousand & 0\textperthousand 
\\

\hline

\end{tabularx}
\label{tab:ad-fdm-comparison}
\end{table}

\subsection{Region-specific identification of material parameters}
Table \ref{median table of opt params} shows the optimized material parameters fitted to the conditioned data from the third cycle across 23 anatomical regions as introduced in Table \ref{region list} for all five cadavers. The first nonlinearity parameter $\alpha_1$ was negative and the second nonlinearity parameter $\alpha_2$ was positive across all specimens, consistent with the pronounced compression-tension asymmetry characteristics of brain tissue \cite{franceschini2006brain}. Due to the two-term Ogden model implementation, the total shear moduli calculated as $\mu = \mu_1 + \mu_2$ have also been presented as a separate parameter for the comparison analysis. Fig \ref{heteromap} illustrates the distribution of different parameters over the tested 23 anatomical regions in coronal, sagittal, and transverse planes of the human brain.

Ranking stiffness by median total shear modulus revealed a 13-times range across the 23 different brain regions, from $44.12 \,  Pa$ (MO) to $568.60 \, Pa$ (LOGM). The four stiffest regions were all lobar gray matter, while the four softest regions were the medulla oblongata (MO), corpus callosum (CC), cerebellum (CB), and temporal white matter (RTWM). All the lobar GM tissues exhibited a stiffer response than the lobar WM tissues. The corpus callosum (CC) was the softest supratentorial structure, consistent with previous works \cite{hinrichsen2023inverse} identifying it as mechanically distinct from other brain regions. The medulla oblongata (MO) was the softest structure overall and also exhibited the most pronounced compression-tension asymmetry with the strongest nonlinearity in terms of both $\alpha_1$ and $\alpha_2$ parameters. Interestingly, LOGM, being the stiffest region, also shows the smallest nonlinearity among all in terms of the nonlinearity parameter $\alpha_1$. The range of $\alpha_2$ across all specimens is much narrower than $\alpha_1$, showing $\alpha_2$ to be more uniform. 

\begin{table}[h!]
    \centering
    \small
    \caption{Two-term Ogden hyperelastic parameters and coefficients of determination calibrated across the brain ($R^2_{psx}$, $R^2_{psy}$, $R^2_{t}$, $R^2_{nsx}$, $R^2_{nsy}$, and $R^2_{c}$ are the coefficients of determination for positive shear loading in X-axis, positive shear loading in Y-axis, tension loading in Z-axis, negative shear loading in X-axis, negative shear loading in Y-axis, and compression loading in Z-axis, respectively).}
    \begin{tblr}{
        width = \linewidth,
        colspec = {Q[c,m,1.4cm] *4{X[c,m]} Q[c,m,0.3cm] *6{X[c,m]}},
        rowsep = 6pt,
        hline{1,4} = {solid},
        hline{3} = {2-5}{solid},
        hline{3} = {7-12}{solid},
    }
    \SetCell[r=2]{c,m} Regions 
        & \SetCell[c=4]{c} Material parameters (two-term Ogden) & & & 
        & 
        & \SetCell[c=6]{c} Coefficient of determination for individual curves & & & & & \\
    \cline{2-5} \cline{7-12}
        & {$\alpha_1$ \\ {[}-{]}} 
        & {$\mu_1$ \\ {[}Pa{]}} 
        & {$\alpha_2$ \\ {[}-{]}} 
        & {$\mu_2$ \\ {[}Pa{]}} 
        & 
        & $R^2_{psx}$ & $R^2_{psy}$ & $R^2_{t}$ & $R^2_{nsx}$ & $R^2_{nsy}$ & $R^2_{c}$ \\
    \hline
    LFGM
    & -11.024 & 404.276 & 29.832 & 10.808
    &
    & 0.938 & 0.932 & 0.969 & 0.929 & 0.956	& 0.976 \\
    LFWM
    & -18.375 & 79.088 & 24.955	 & 42.276
    &
    & 0.929	 & 0.906	 & 0.958	 & 0.956 & 0.849 & 0.962 \\
    \hline
    RFGM
    & -16.380 &	253.957 & 24.875 &	16.98
    &
    & 0.946 &	0.963 &	0.943 & 0.949 &	0.878 &	0.884 \\
    \hline
    RFWM
    & -14.626 &	251.755 & 25.082 &	34.727
    &
    & 0.943 &	0.893 &	0.913 &	0.885 &	0.895 &	0.913 \\
    \hline
    LPGM
    & -17.472 &	272.656 &	41.186 &	1.041
    &
    & 0.924 & 0.888 &	0.889 &	0.978 &	0.959 &	0.981 \\
    \hline
    LPWM
    & -25.867 &	66.069 &	21.129 &	113.086
    &
    & 0.910 &	0.943 &	0.872 &	0.844 &	0.845 &	0.939 \\
    \hline
    RPGM
    & -22.242 &	172.455 &	27.810 &	145.076
    &
    & 0.958 &	0.973 &	0.989 &	0.799 &	0.937 &	0.947 \\
    \hline
    RPWM
    & -23.575 &	122.215 &	20.285 &	96.036
    &
    & 0.897 &	0.927 &	0.817 &	0.927 &	0.941 &	0.909 \\
    \hline
    LOGM
    & -9.714 &	404.010 &	23.977 &	51.397
    &
    & 0.937 &	0.950 &	0.938 &	0.842 &	0.850 &	0.781 \\
    \hline
    LOWM
    & -17.079 &	44.836 &	21.529 &	77.208
    &
    & 0.987 &	0.992 &	0.962 &	0.943 &	0.961 &	0.927 \\
    \hline
    ROGM
    & -12.912 &	379.428 &	41.322 &	23.829
    &
    & 0.938 &	0.923 &	0.905 &	0.958 &	0.949 &	0.977 \\
    \hline
    ROWM
    & -44.184 &	5.350 &	36.348 &	36.808
    &
    & 0.926 &	0.969 &	0.983 &	0.912 &	0.929 &	0.927 \\
    \hline
    LTGM
    & -19.826 &	44.002 &	20.696 &	19.355
    &
    & 0.946 &	0.934 &	0.924 &	0.841 &	0.934 &	0.837 \\
    \hline
    LTWM
    & -18.272 & 208.664 & 30.040 & 29.742 
    &
    & 0.942 & 0.933 & 0.957 & 0.874 & 0.771 & 0.881 \\
    \hline
    RTGM
    & -18.218 &	109.805 &	34.345 &	48.954
    &
    & 0.929 &	0.961 &	0.973 &	0.921 &	0.871 &	0.896 \\
    \hline
    RTWM
    & -22.150 &	43.820 &	24.347 &	16.590
    &
    & 0.913 &	0.848 &	0.938 &	0.915 &	0.783 &	0.908 \\
    \hline
    CB
    & -17.626 &	77.121 &	25.173 &	15.462
    &
    & 0.980 &	0.972 &	0.941 &	0.865 &	0.799 &	0.843 \\
    \hline
    LTH
    & -17.017 &	75.024 &	21.470 &	31.206
    &
    & 0.933 &	0.961 &	0.963 &	0.932 &	0.958 &	0.946 \\
    \hline
    RTH
    & -16.613 &	74.614 &	16.856 &	84.975
    &
    & 0.941 &	0.938 &	0.951 &	0.888 &	0.945 &	0.887 \\
    \hline
    CC
    & -18.024 &	16.116 &	17.699 & 32.317
    &
    & 0.857 &	0.922 &	0.934 &	0.932 &	0.876 &	0.958 \\
    \hline
    PONS
    & -11.795 &	131.831 &	37.035 &	15.931
    &
    & 0.916 &	0.941 &	0.834 &	0.941 &	0.937 &	0.966 \\
    \hline
    MB
    & -14.673 &	271.007 &	31.613 &	39.768
    &
    & 0.953 &	0.894 &	0.954 &	0.960 &	0.865 &	0.959 \\
    \hline
    MO
    & -50.637 &	3.876 &	40.870 &	7.803
    &
    & 0.901 &	0.826 &	0.856 &	0.954 &	0.970 &	0.894 \\
    \hline
    \end{tblr}
    \label{median table of opt params}
\end{table}

\newcommand{\gridrow}[7]{%
\noindent\adjustbox{max width=\linewidth}{%
\begin{tabular}{c@{\hspace{2mm}}c@{\hspace{2mm}}c@{\hspace{2mm}}c}
\adjustbox{valign=c}{\rotatebox{90}{#7}} &
\adjustbox{valign=c}{\includegraphics[height=5cm]{#1}}\adjustbox{valign=c}{\includegraphics[height=5cm]{#2}} &
\adjustbox{valign=c}{\includegraphics[height=5cm]{#3}}\adjustbox{valign=c}{\includegraphics[height=5cm]{#4}} &
\adjustbox{valign=c}{\includegraphics[height=5cm]{#5}}\adjustbox{valign=c}{\includegraphics[height=5cm]{#6}} \\
\end{tabular}}\\[3mm]
}

\begin{figure}[htbp]
\centering
\gridrow{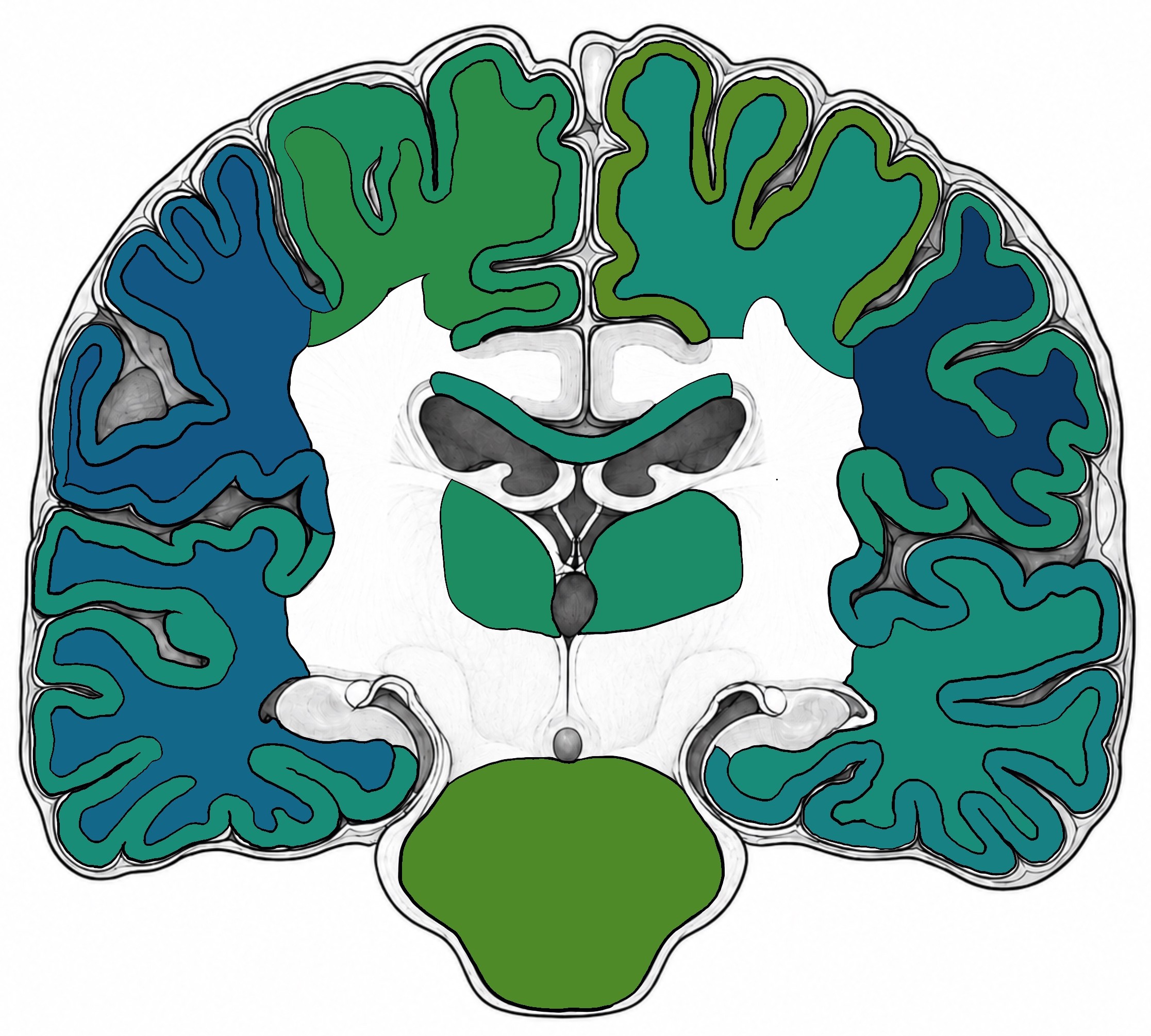}{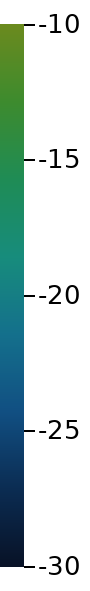}{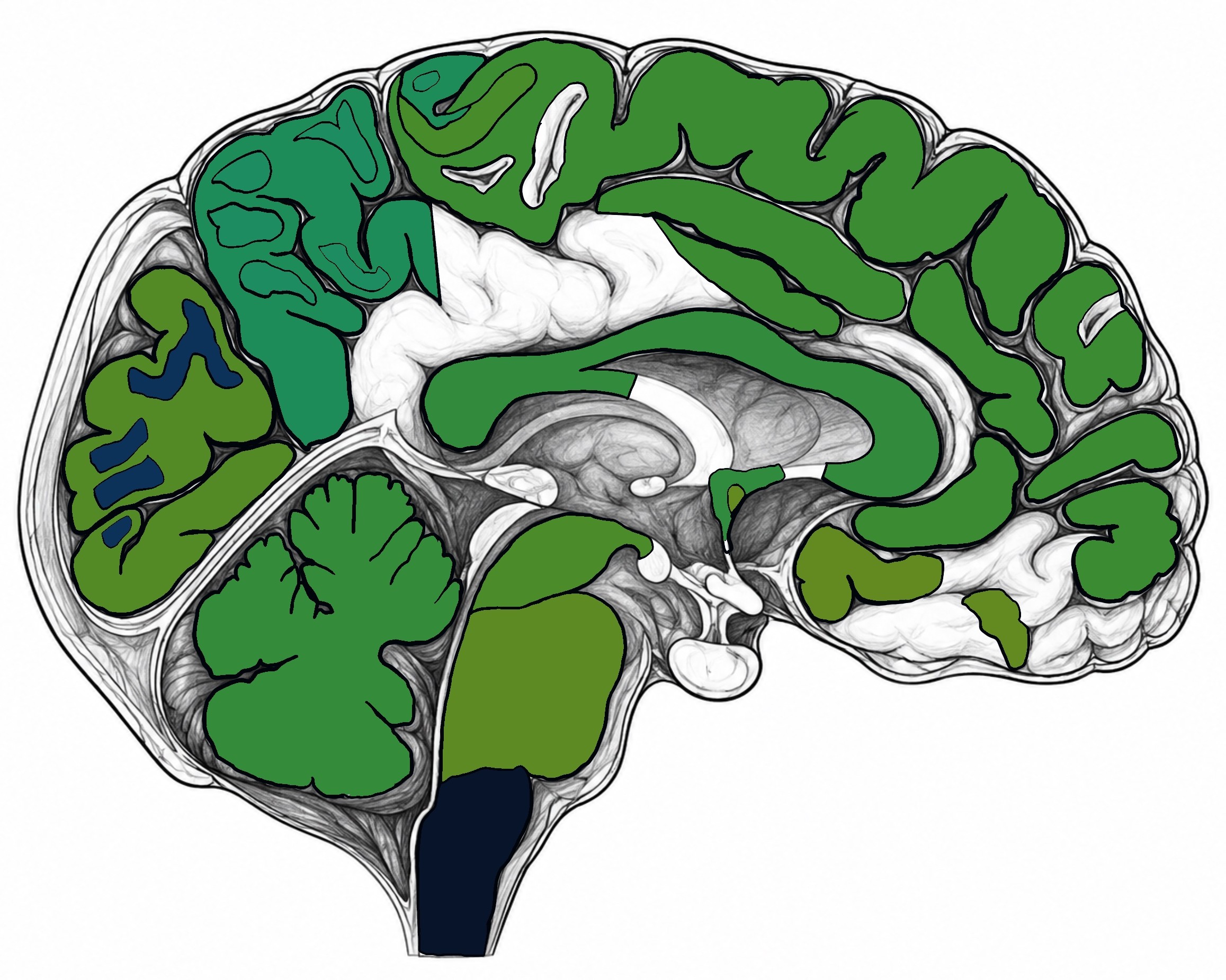}{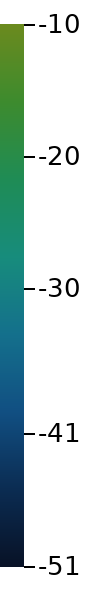}{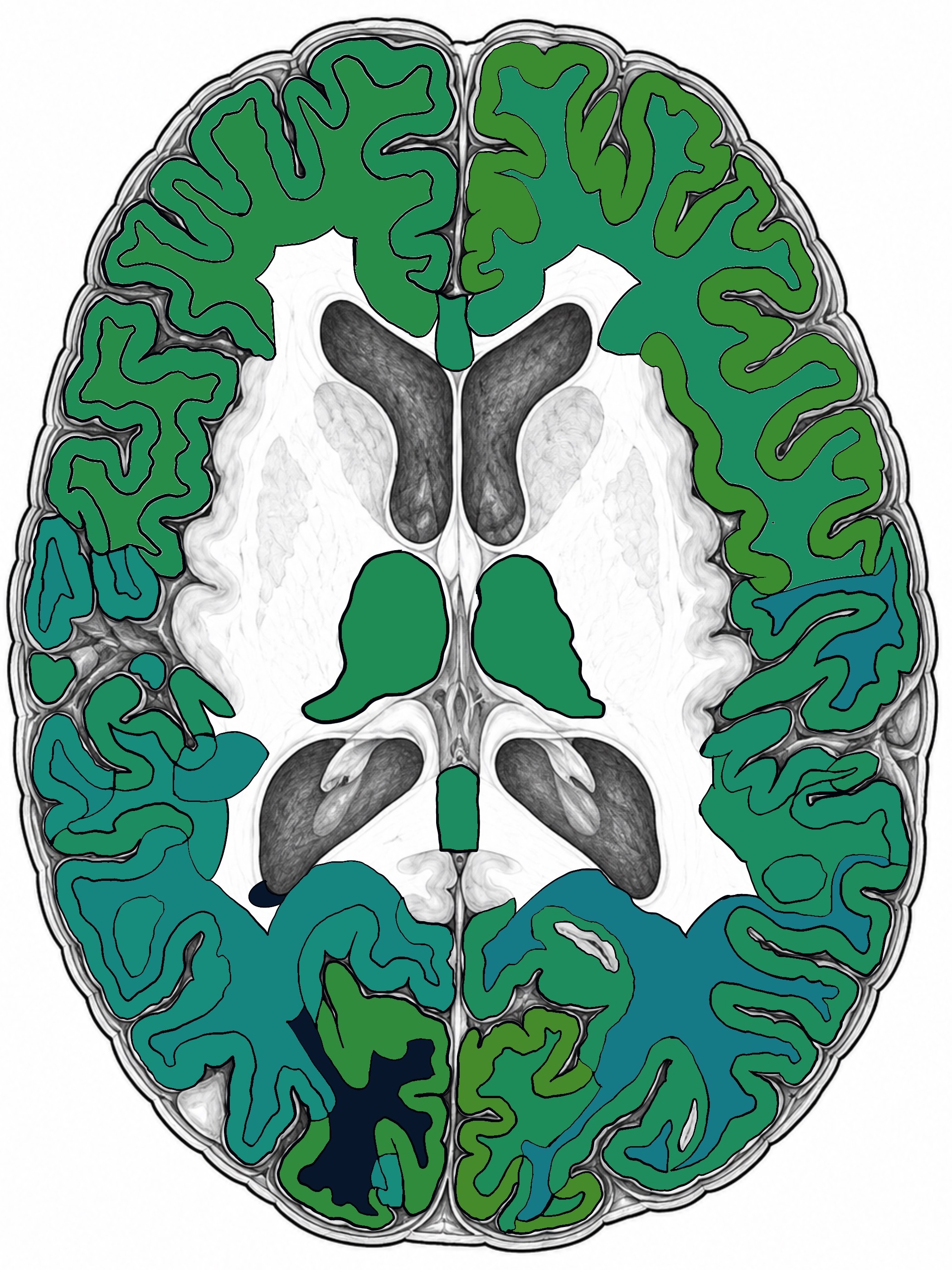}{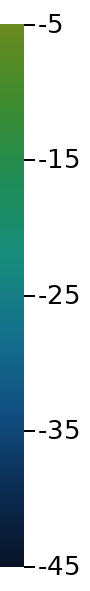}{a) $\alpha_1$}
\gridrow{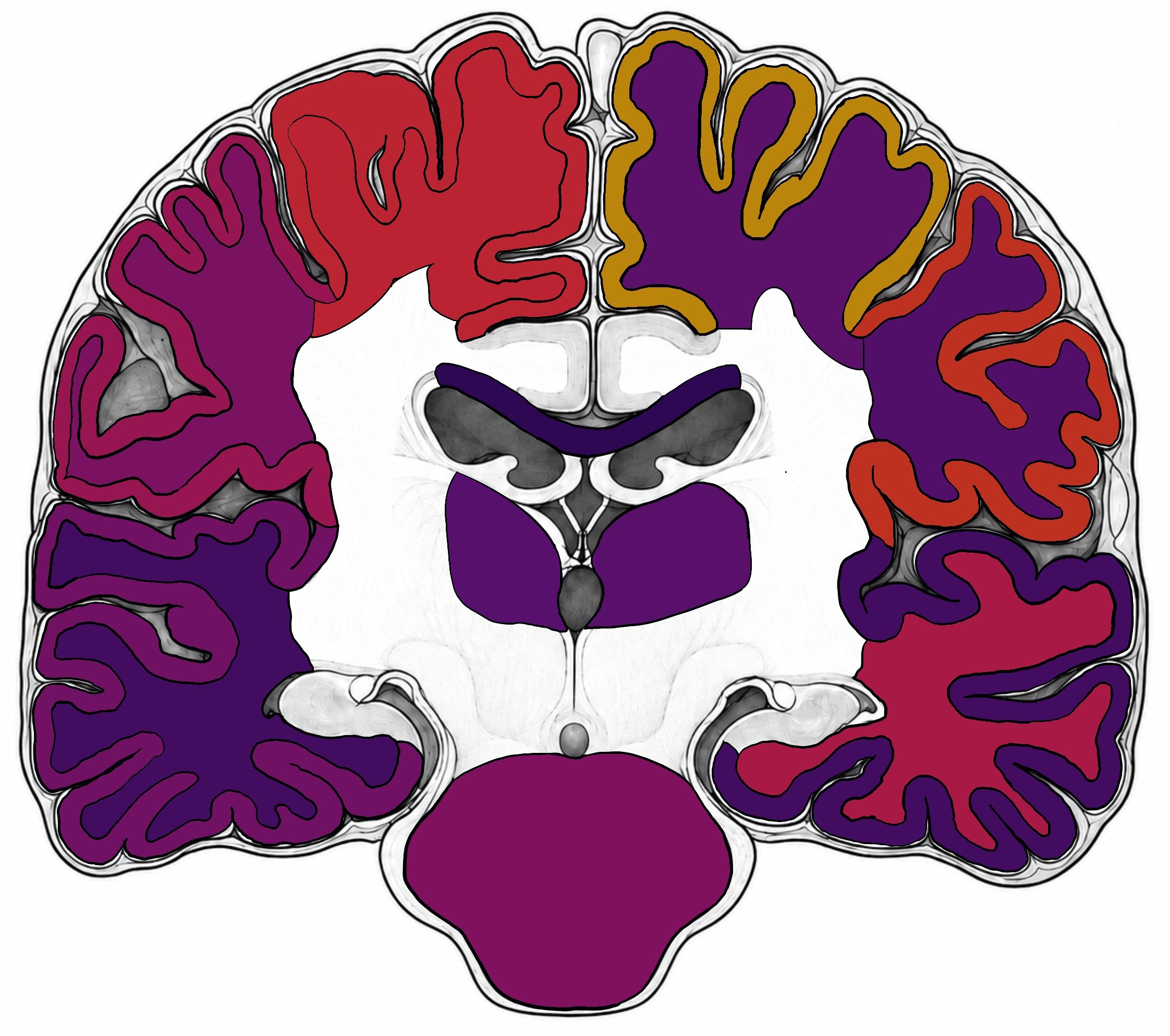}{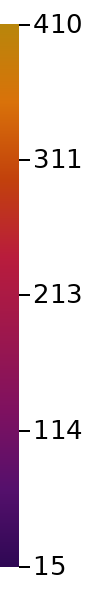}{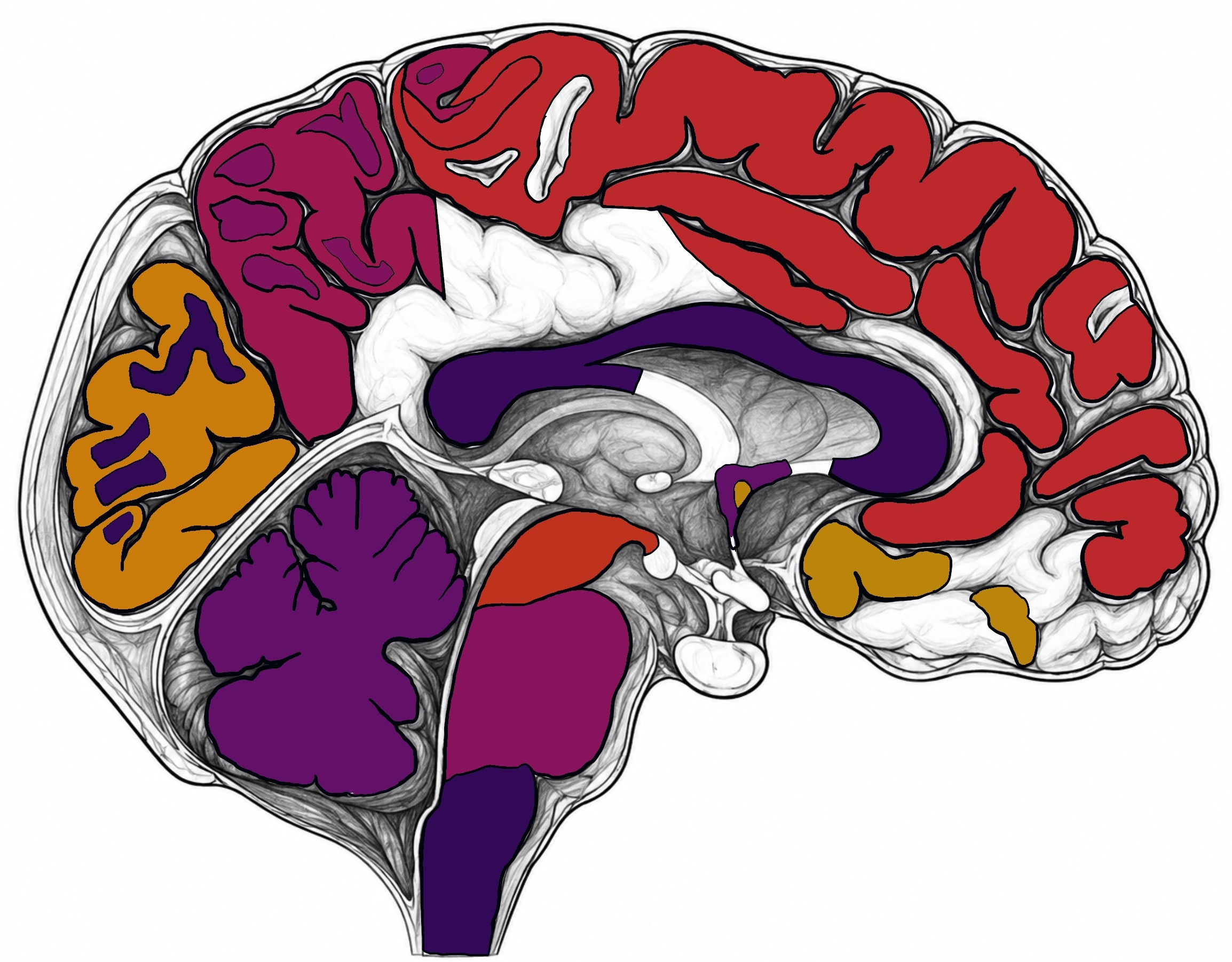}{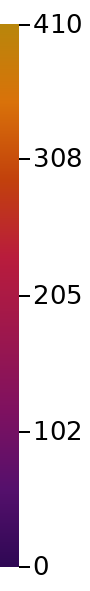}{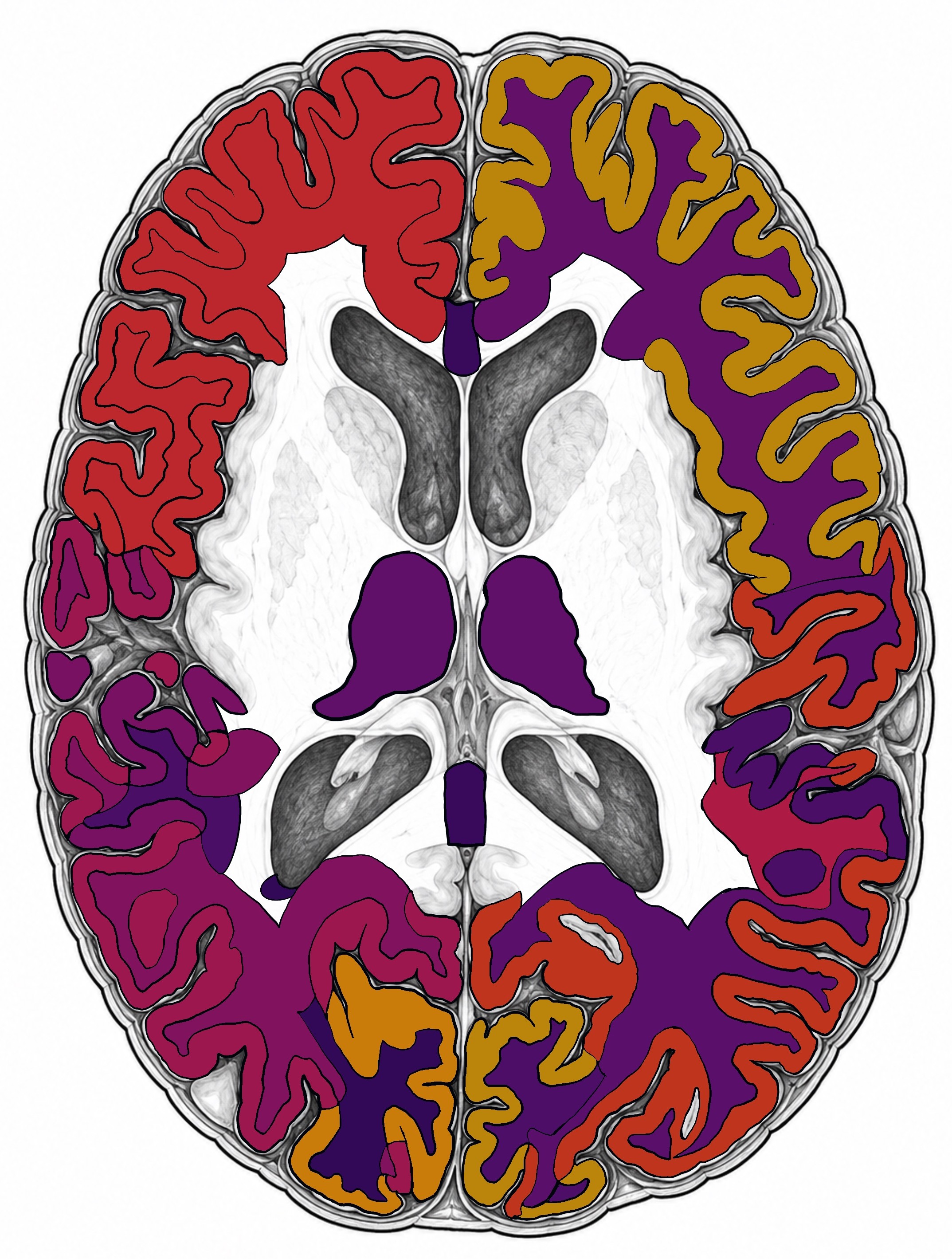}{mu1_sag_axial.png}{b) $\mu_1$ (in Pa)}
\gridrow{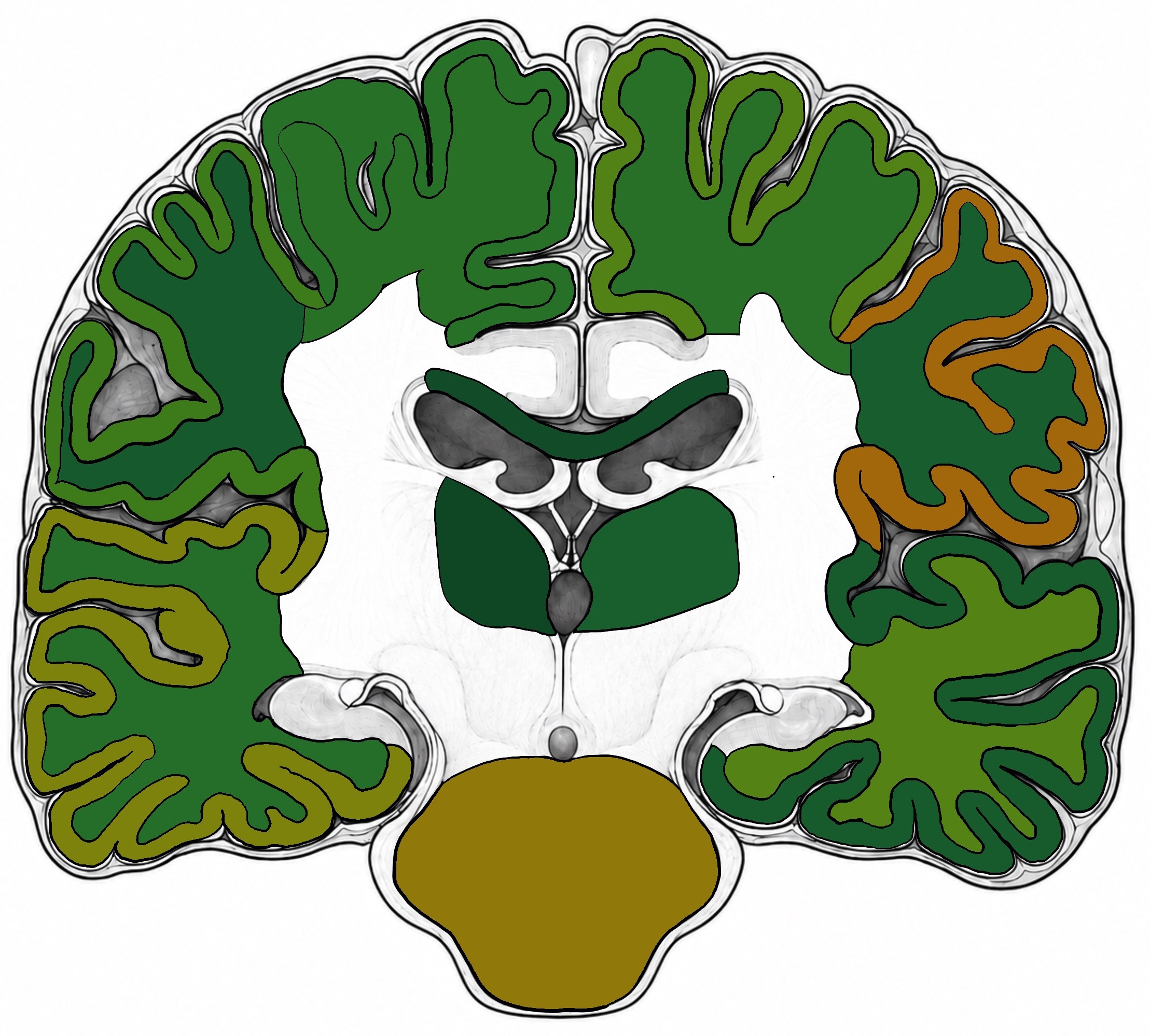}{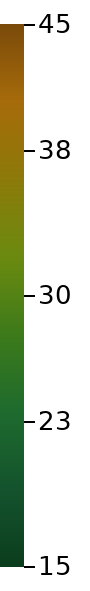}{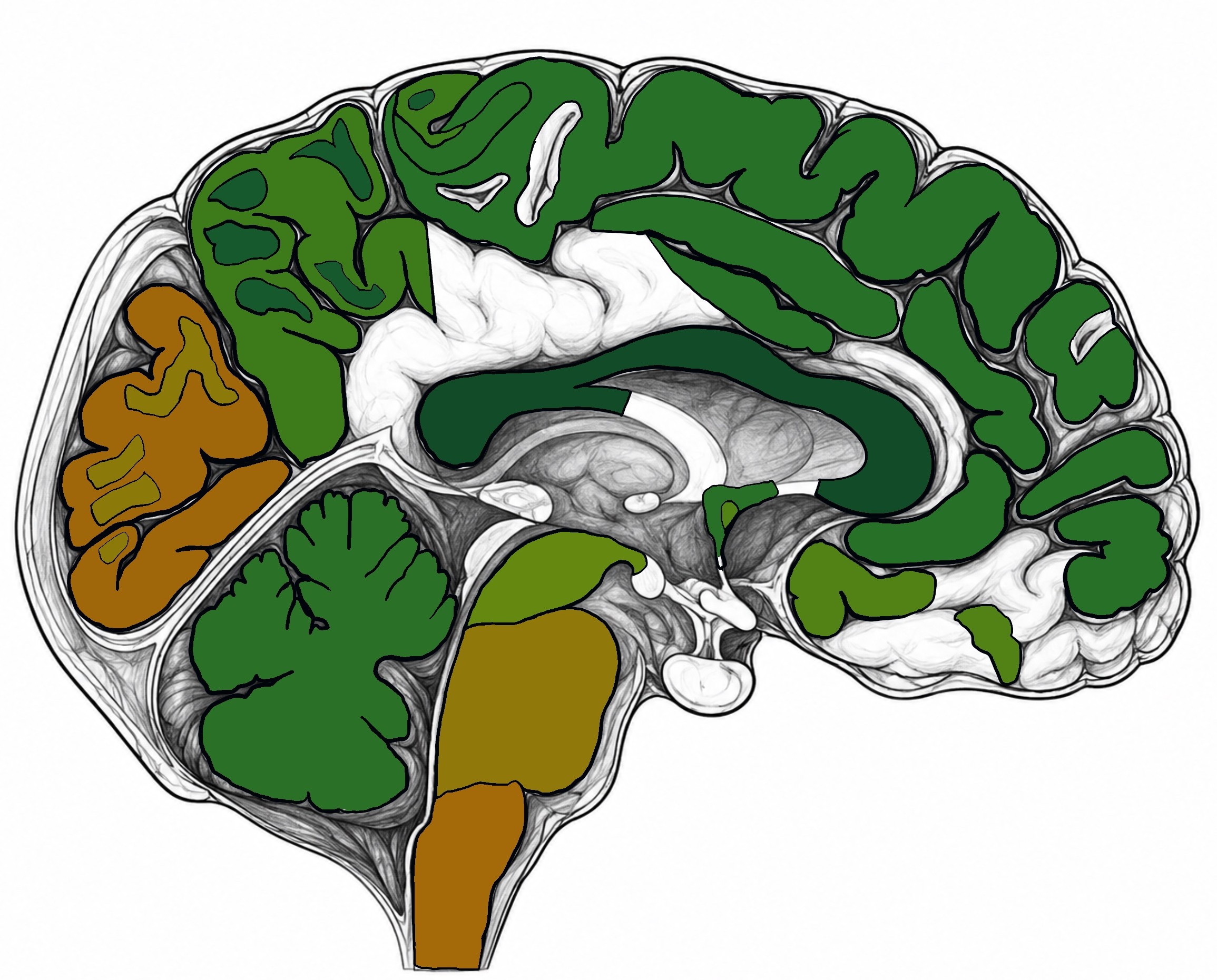}{alpha2_cor_sag_axial.png}{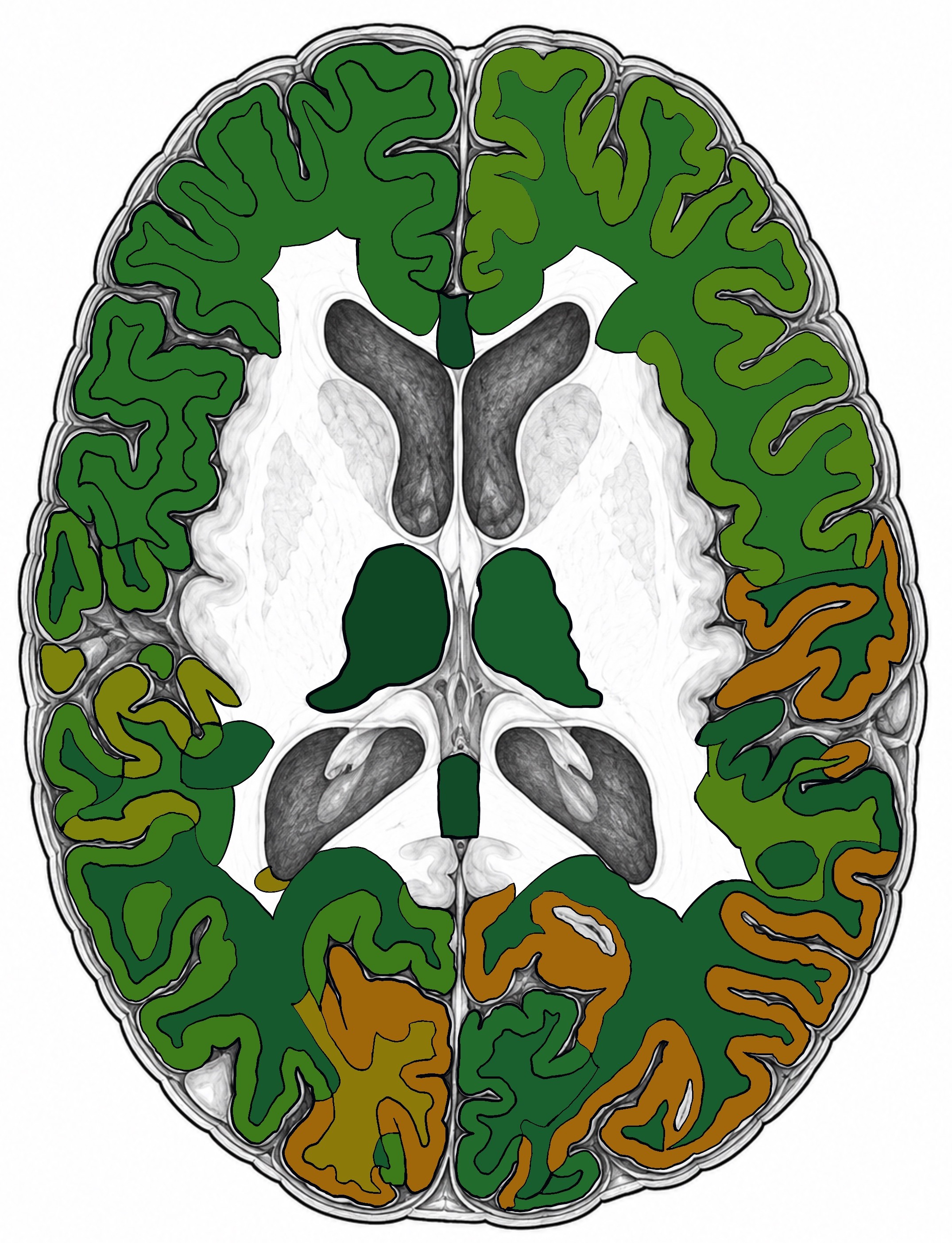}{alpha2_cor_sag_axial.png}{c) $\alpha_2$}
\gridrow{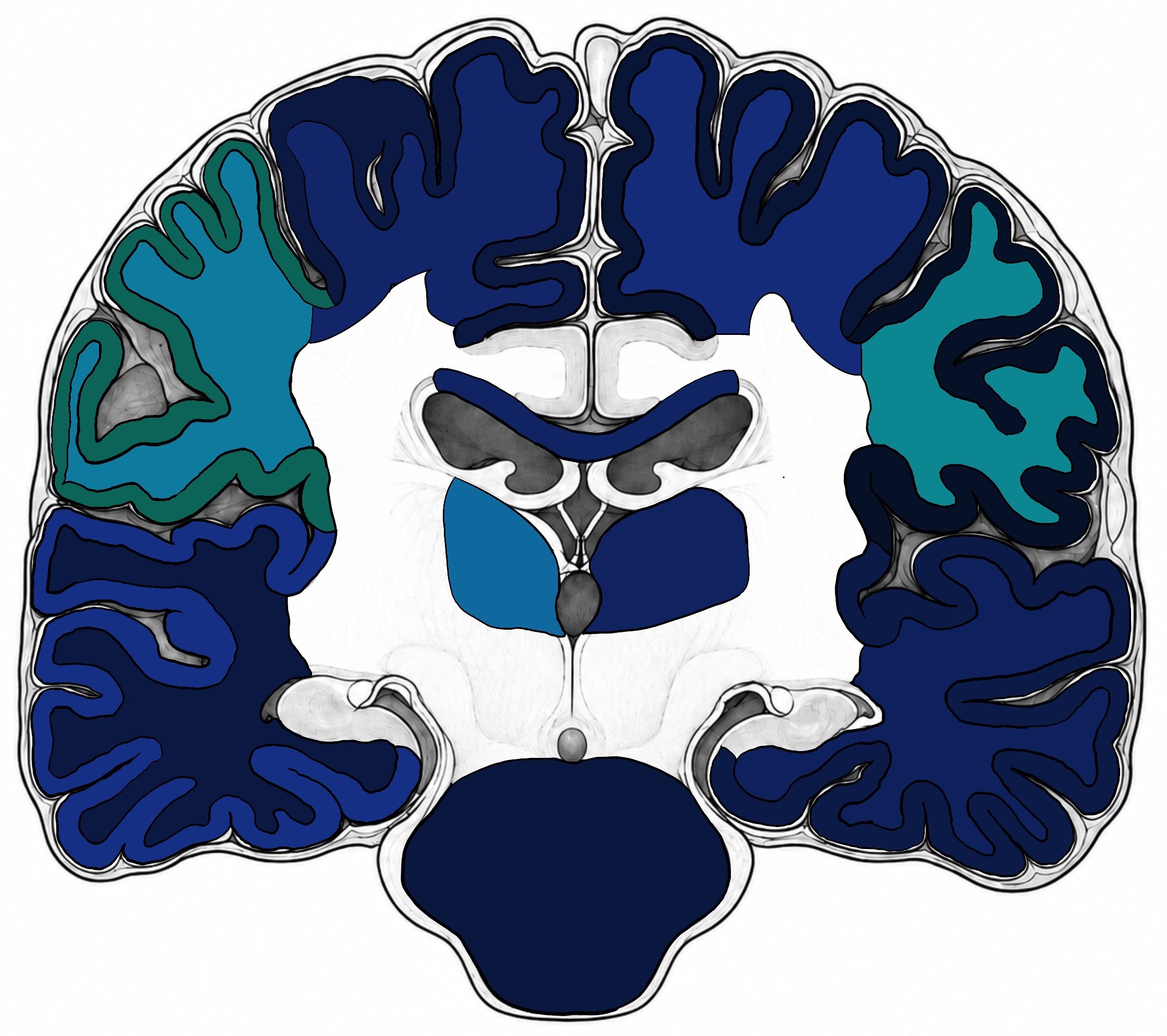}{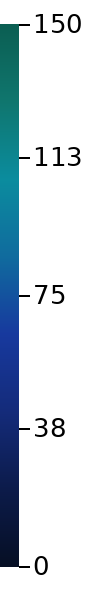}{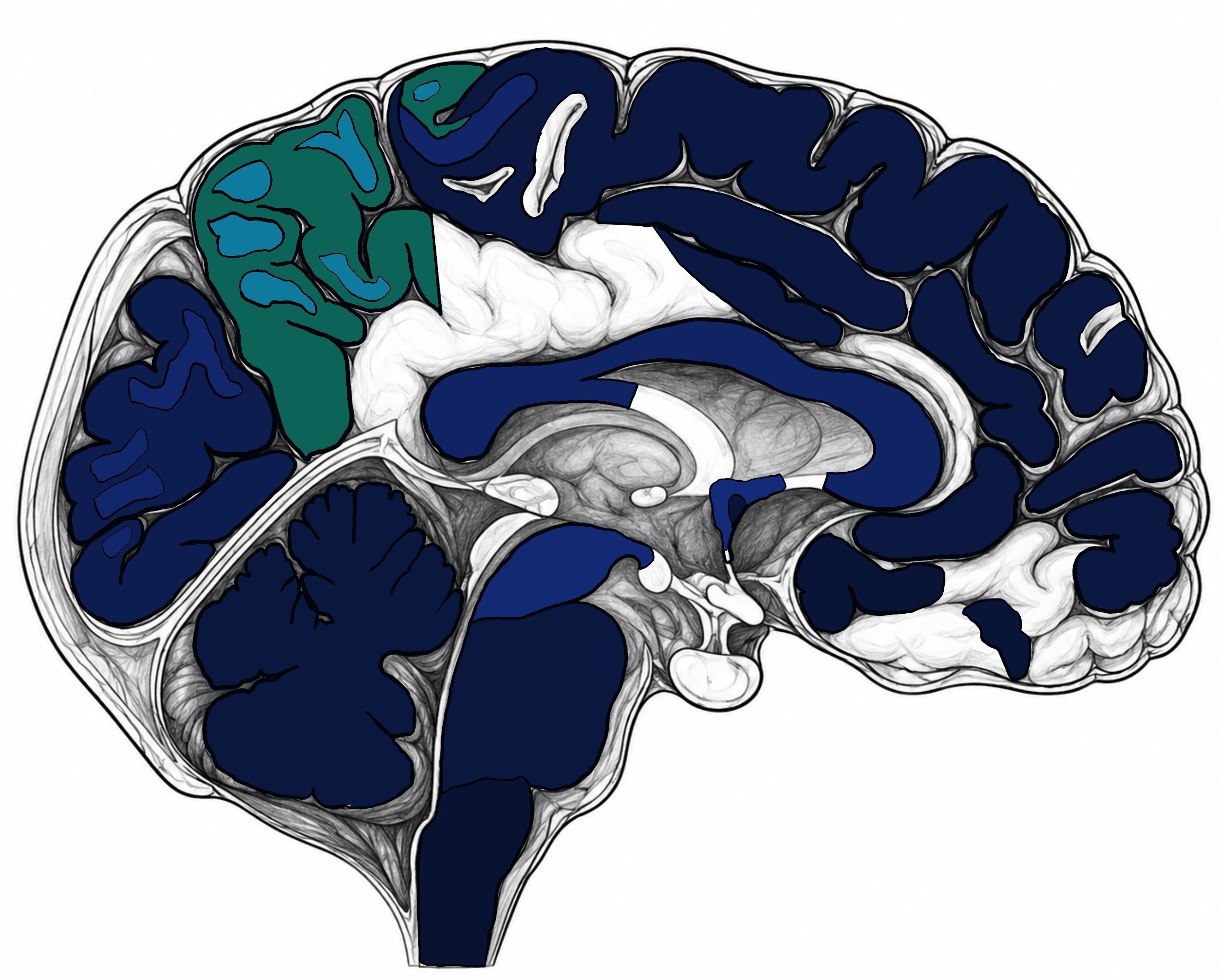}{mu2_cor_sag_axial.png}{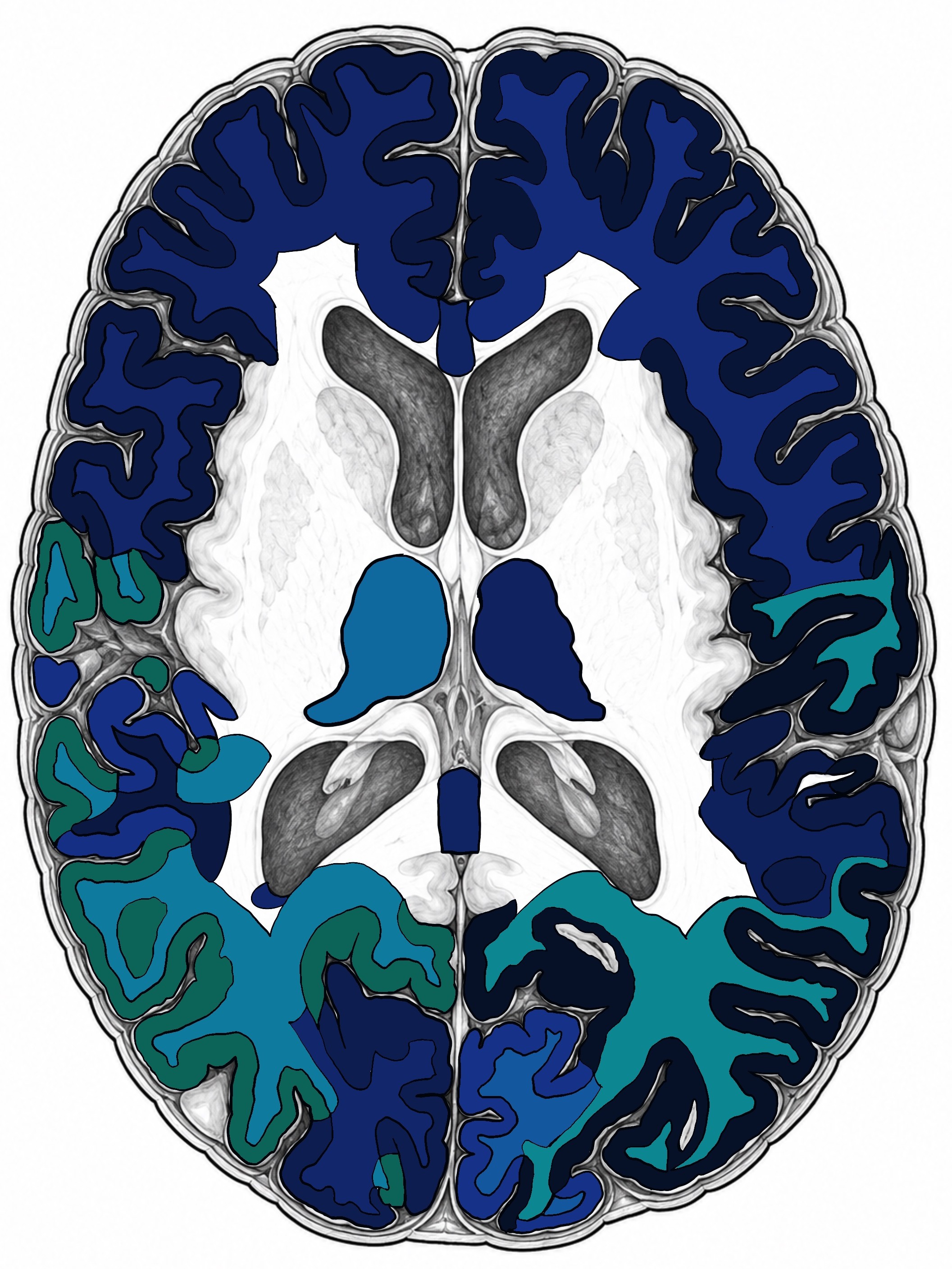}{mu2_cor_sag_axial.png}{d) $\mu_2$ (in Pa)}

\caption{Distribution of two-term Ogden parameters - a) $\alpha_1$ nonlinearity, b) $\mu_1$ shear modulus, c) $\alpha_2$ nonlinearity, and d) $\mu_2$ shear modulus over coronal, sagittal, and transverse slices of the brain, illustrating all 23 different anatomical regions (These figures do not depict the exact anatomical boundaries of the different regions; rather, they are representative illustrations).}
\label{heteromap}
\end{figure}

\subsubsection{Gray matter versus white matter}
\begin{figure}[h!]
    \centering

    \begin{subfigure}{\textwidth}
        \centering
        \includegraphics[width=\textwidth]{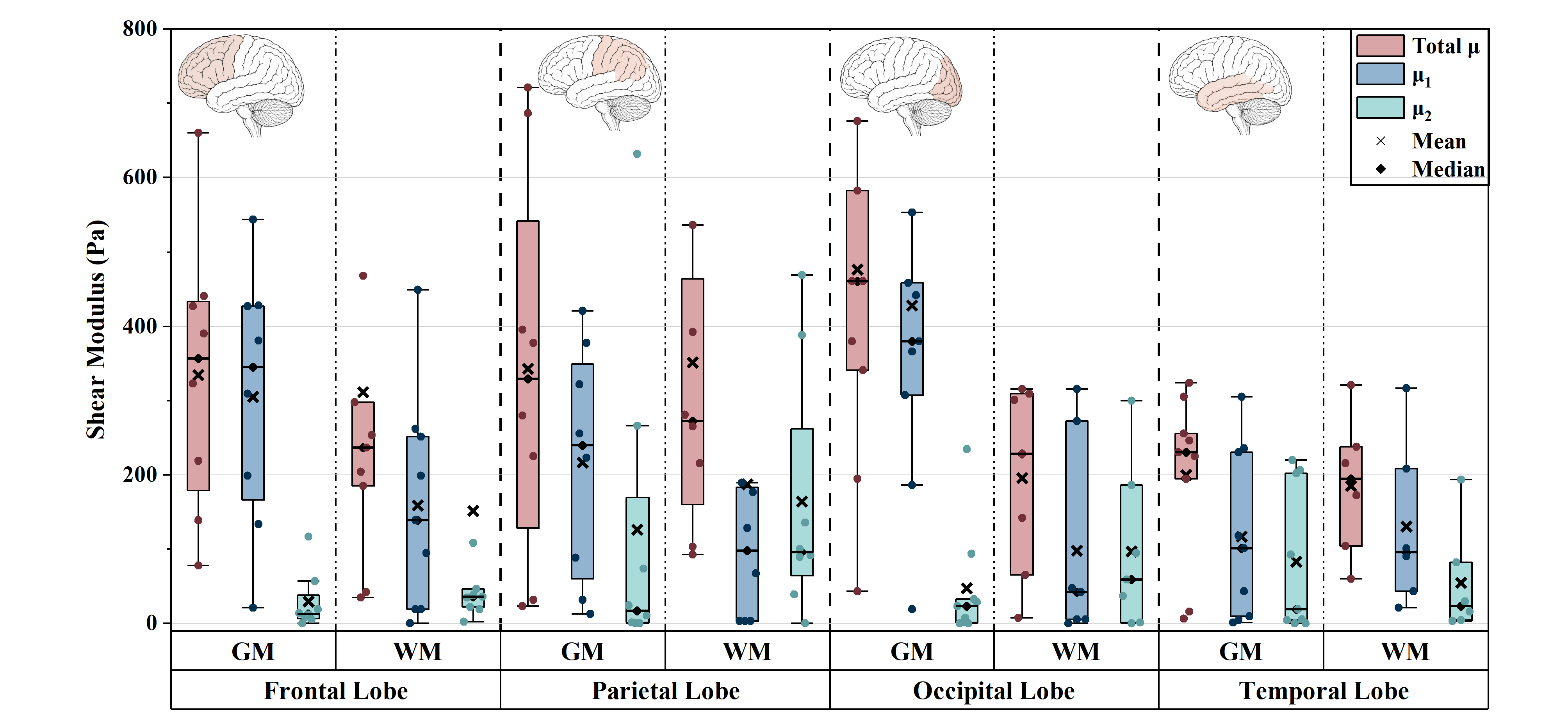}
        \label{fig:plot1}
    \end{subfigure}

    \begin{subfigure}{\textwidth}
        \centering
        \includegraphics[width=1\textwidth]{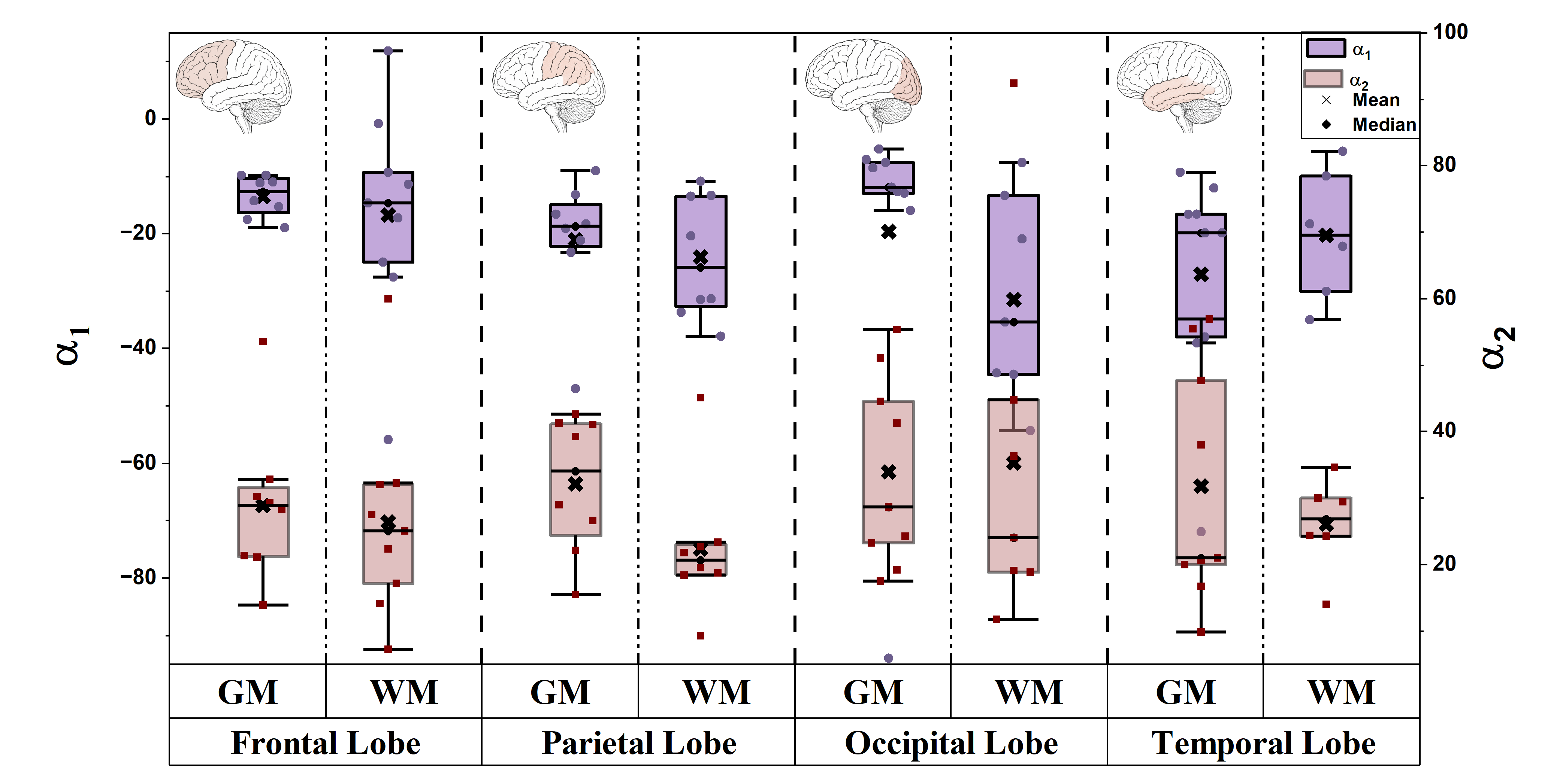}
        \label{fig:plot2}
    \end{subfigure}

    \caption{Comparison of two-term Ogden parameters between gray and white matter across all four lobes.}
    \label{tab:gm vs wm step5}
\end{figure}

GM and WM tissues were compared among the four cerebral lobes after pooling both hemisphere sample specimens using a Mann-Whitney U test, also shown in Table \ref{gm vs wm step5}. Fig \ref{tab:gm vs wm step5} illustrates all Ogden parameters categorized into GM and WM across the four lobes as box-whisker plots with interquartile range (IQR), mean, median, and individual scatter points altogether. GM exhibited a higher median than WM in terms of total shear modulus across all four lobes, however, this difference reached statistical significance only in the occipital lobe $(p=0.02)$ with a large effect size $(r=-0.68)$. The total $\mu$ is mainly dominated by the first-term shear modulus $\mu_1$, as it is generally overall higher in magnitude. The first shear modulus $\mu_1$ was also significantly higher in the occipital GM than in the occipital WM $(p=0.01; r=-0.78;\text{large effect})$. The first term shear modulus was consistently higher in GM than WM in all four lobes, with a large effect size in the frontal and occipital lobes and a medium effect size in the parietal lobe. The difference in this trend becomes very negligible in the temporal lobe. The second shear modulus $\mu_2$ showed a contrary response, with a higher value for WM than GM across all four lobes, though this did not reach statistical significance in any lobe. Though none were significant, the reversal trend has a medium effect size in the frontal, parietal, and occipital lobes. Neither the nonlinearity parameters $\alpha_1$ nor $\alpha_2$ differed significantly between tissue types in any lobe (all \,\, $p>0.05$). But for both parameters, they showed a consistent $GM>WM$ trend. Though none were significant, the occipital and parietal lobes showed large effect sizes for the parameters $\alpha_1$ and $\alpha_2$, respectively. The GM showed a less negative $\alpha_1$ and a more positive $\alpha_2$, which indicates slightly weaker compression and stronger tension asymmetry behavior.

\begin{table}[h!]
    \centering
    \caption{Mann-Whitney U test comparing gray and white matter for all four lobes. Rank-biserial correlation (r) and effect size have also been given for all parameters.The effect has been classified as negligible $\left[ |r|<0.1 \right]$, small $\left[ |r|<(0.1-0.3) \right]$, medium $\left[ |r|<(0.3-0.5) \right]$, large $\left[ |r|>0.5\right]$}
    \begin{tabular}{|c|c|c|c|c|c|}
    \hline
    Lobe & Parameters &  p-value & r & Effect & Direction \\ \hline
    \multirow{5}{*}{Frontal lobe} & $\alpha_1$ & 0.81& -0.08& negligible & GM>WM \\
                                    & $\mu_1$ & 0.09& -0.50& large & GM>WM \\
                                    & $\alpha_2$ & 0.67& -0.14& small & GM>WM \\
                                    & $\mu_2$ & 0.17& 0.42& medium & WM>GM \\
                                    & Total $\mu$ & 0.48& -0.22& small & GM>WM \\ \hline
    \multirow{5}{*}{Parietal lobe} & $\alpha_1$ & 0.57& -0.19& small & GM>WM \\
                                    & $\mu_1$ & 0.19& -0.41& medium & GM>WM \\
                                    & $\alpha_2$ & 0.10& -0.50& large & GM>WM \\
                                    & $\mu_2$ & 0.23& 0.37& medium & WM>GM \\
                                    & Total $\mu$ & 1.00& 0.00& negligible & GM>WM \\ \hline
    \multirow{5}{*}{Occipital lobe} & $\alpha_1$ & 0.07& -0.56& large & GM>WM \\
                                    & $\mu_1$ & 0.01& -0.78& large & GM>WM \\
                                    & $\alpha_2$ & 0.61& -0.17& small & GM>WM \\
                                    & $\mu_2$ & 0.30& 0.33& medium & WM>GM \\
                                    & Total $\mu$ & 0.02& -0.68& large & GM>WM \\ \hline
    \multirow{5}{*}{Temporal lobe} & $\alpha_1$ & 0.69& 0.15& small & GM>WM \\
                                    & $\mu_1$ & 0.86& 0.07& negligible & GM>WM \\
                                    & $\alpha_2$ & 0.95& -0.04& negligible & WM>GM \\
                                    & $\mu_2$ & 0.78& -0.11& small & WM>GM \\
                                    & Total $\mu$ & 0.61& -0.18& small & GM>WM \\ \hline
    \end{tabular}
    
    \label{gm vs wm step5}
\end{table}

To look into the overall brain-wide tissue type difference and increase statistical power beyond the lobe-level comparisons, we also compared total GM versus WM by pooling together the specimens across both hemispheres and all four cerebral lobes using a Mann-Whitney U test, also shown in Table \ref{gm vs wm pooled}. The sample size is $N=34$ for GM and $N=30$ for WM. The first shear modulus $\mu_1$ was the only parameter to reach statistical significance in the pooled comparison, with the GM showing a higher pooled median than WM $(p=0.01, r=-0.39, \text{medium effect})$. It was also consistent with the trend of $GM>WM$, as it was also observed across all four cerebral lobes. This same trend was also visible in total $\mu$ across all lobes and in pooled comparisons, yet the total $\mu$ itself did not reach statistical significance $(p=0.13)$. This small effect size of total $\mu$ relative to the much more significant $\mu_1$ is due to the reverse trend of parameter $\mu_2$. It is consistently higher in WM than GM across all four lobes and the pooled comparison. This reversal trend partially cancels the $GM>WM$ advantage in $\mu_1$ inside the total $\mu$. The nonlinearity parameters $\alpha_1$ and $\alpha_2$ showed no significant differences but a consistent $GM> WM$ trend in the pooled comparison. 

\begin{table}[h!]
    \centering
    \caption{Mann-Whitney U test comparing gray and white matter by taking all four lobes specimens together. Rank-biserial correlation (r) and effect size have also been given for all parameters.The effect has been classified as negligible $\left[ |r|<0.1 \right]$, small $\left[ |r|<(0.1-0.3) \right]$, medium $\left[ |r|<(0.3-0.5) \right]$, large $\left[ |r|>0.5\right]$}
    \begin{tabular}{|c|c|c|c|c|}
    \hline
    Parameters &  p-value & r & Effect & Direction \\ \hline
    $\alpha_1$ & 0.19& -0.19& small & GM>WM \\
    $\mu_1$ & 0.01& -0.39& medium & GM>WM \\
    $\alpha_2$ & 0.13& -0.22& small & GM>WM \\
    $\mu_2$ & 0.06& 0.28& small & WM>GM \\
    Total $\mu$ & 0.13& -0.22& small & GM>WM \\ \hline
    \end{tabular}
    
    \label{gm vs wm pooled}
\end{table}

Table \ref{cc vs cr} compares the WM regions of the brain mainly between two categories: CC and corona radiata (CR). Here, the corona radiata is basically a group formed by all four major WM lobes taken across both hemispheres. We conducted a Mann-Whitney U test alongside a rank-biserial correlation comparing two independent groups for all parameters. The tests showed that total shear modulus $\mu$ is significantly higher in the corona radiata than in the corpus callosum (nearly 4 times the difference, $p=0.01$, $r=0.77$, large effect). This reveals the corpus callosum as the softest WM structure in the brain by a wide margin. It was mainly driven by the first shear modulus $\mu_1$ being significantly higher in the corona radiata than in the corpus callosum (nearly a 5-times difference), though it did not reach significance due to the small sample size of the corpus callosum $(N=4)$. A similar non-significant but large effect trend was seen for the nonlinearity parameter $\alpha_2$. Every individual component of the corona radiata had a higher median total shear modulus $\mu$ than the corpus callosum.

\begin{table}[h!]
    \centering
     \caption{Mann-Whitney U test comparing corpus callosum (CC) and corona radiata (CR). Rank-biserial correlation (r) and effect size have also been given for all parameters.The effect has been classified as negligible $\left[ |r|<0.1 \right]$, small $\left[ |r|<(0.1-0.3) \right]$, medium $\left[ |r|<(0.3-0.5) \right]$, large $\left[ |r|>0.5\right]$}
    \begin{tabular}{|c|c|c|c|c|}
    \hline
    Parameters &  p-value & r & Effect & Direction \\ \hline
    $\alpha_1$ & 0.62& -0.17& small & CC>CR \\
    $\mu_1$ & 0.07& 0.58& large & CR>CC \\
    $\alpha_2$ & 0.09& 0.53& large & CR>CC \\
    $\mu_2$ & 0.42& 0.27& small & CR>CC \\
    Total $\mu$ & 0.01& 0.77& large & CR>CC \\ \hline
    \end{tabular}
   
    \label{cc vs cr}
\end{table}

\section{Discussion}
In this work, we have characterized the multiaxial multimodal mechanical behavior of human brain tissues and developed a JAX-based differentiable finite element framework, \texttt{DiffHYPER}, for hyperelasticity characterization. This differentiable framework was used as an inverse workflow for estimating region-specific Ogden model parameters. These material parameters are essential for realistic computational finite element simulations. The implementation of the two-term Ogden material model helped to fit the multiaxial multimodal experimental data precisely.

\subsection{Importance of Ogden model parameters}

The sensitivity analysis of Ogden model parameters in forward simulation shows interpretability under multiaxial multimodal loading conditions. All parameters exhibit distinct characteristics to model such a complex loading protocol. The nonlinearity parameter $\alpha_1$ seems to govern the combined in-plane bidirectional negative shear and compressive loading protocol. Whereas parameter $\alpha_2$ governs the combined in-plane bidirectional positive shear and tensile loading protocol. It also essentially models the pronounced tension-compression asymmetry found in brain tissue. The nonlinearity parameter $\alpha_1$ is necessary to model the stiffer compressive response, whereas parameter $\alpha_2$ models a comparatively compliant tensile response.
The shear modulus $\mu_1$ acts as a stiffness scalar that uniformly amplifies both the shear and axial components of the loading, with a $\sim 2.3 \times$ stronger effect in the combined in-plane bidirectional negative shear and compressive loading. On the other hand, shear modulus $\mu_2$ acts as a stiffness scalar that uniformly amplifies both the shear and axial components of the loading, with a $\sim 3.3 \times$ stronger effect in the combined in-plane bidirectional positive shear and tension loading. This direction-based inclination of the shear moduli also demonstrates differences found between gray and white matter. The shear modulus $\mu_1$ was found to be significantly higher in GM than in WM. It can be interpreted as GM showing higher stiffness towards compressive loading through the shear modulus $\mu_1$. Therefore, the nonlinear parameters determine the response related to which multiaxial loading is nonlinear and by how much, whereas the shear moduli estimate overall stiffness magnitude within each combined loading response, applied uniformly across its coupled shear and axial components. This two-term Ogden model seeks to decouple the response to a multiaxial multimodal loading protocol into tension and compression compartments, combined with biaxial shear. However, the responses to the shear and axial components of each compartment remain mechanically coupled in the Ogden model formulation. A single-term Ogden model cannot accurately model such multimodal loading scenarios, as has been found in previous studies \cite{moran2014fitted}. This parameter sensitivity analysis is also essential to verify the well-posedness of the inverse parameter identification problem.

\subsection{Differentiable Inverse workflow}

In this study, we presented \texttt{DiffHYPER}, a GPU-accelerated, differentiable finite element framework for nonlinear hyperelasticity. \texttt{DiffHYPER} is fully vectorized, computes the Jacobian matrix via automatic differentiation (AD) and Jacobian-vector products (JVPs) instead of manual derivations. It also allows handling of the nonlinear Ogden constitutive model and solves the balance laws using an iterative Newton scheme. In the inverse setting, we calibrated Ogden parameters against multiaxial multimodal testing data for 23 different anatomical brain regions across five cadavers. All six different losses computed from six different force responses were minimized using a multi-objective gradient-based optimization. The gradients are computed in an automatic vectorized manner in a single reverse pass with the help of automatic differentiation and implicit differentiation. Additionally, sensitivity analysis of the loss function with respect to Ogden model parameters showed differentiable capabilities of \texttt{DiffHYPER}, which led to automatic end-to-end computation of gradients through the solver. AD performed $\sim 3 \times$ faster gradient computation over the FD method on a GPU. With the help of sensitivity analysis, \texttt{DiffHYPER} executed inverse parameter identification with the help of gradient-based optimization. 

\subsection{Tissue and Regional heterogeneity}

All the post-processing statistical analyses were performed over batches 2-5, excluding batch 1 due to formalin preservation. The estimated Ogden material parameters across 23 different regions were represented by their median over four cadavers, as shown in Table \ref{median table of opt params}. Our results confirm that GM is stiffer than WM, which is consistent with previous multimodal testing works of human brain tissue. The parameter sensitivity analysis will help to interpret the findings, both at the level of lobe-wise and pooled comparison. In the lobe-wise comparison, both the shear moduli $\mu_1$ and $\mu$ were higher in GM than WM in all four lobes, with the occipital lobe achieving statistical significance as shown in Table \ref{gm vs wm step5}. In the level of all lobes pooled comparison, $\mu_1$ shear modulus was significantly higher in GM than in WM, as shown in Table \ref{gm vs wm pooled}. This indicates that GM has a significantly higher stiffness scalar than WM, one that uniformly amplifies shear and axial components of the combined loading response, with a stronger contribution towards the combined compression and biaxial negative shear part of the loading response. The second shear modulus $\mu_2$ showed a non-significant but consistently reversed trend (WM>GM) in both lobe-wise and pooled comparisons. This reversal trend indicates that WM exhibits a significantly higher stiffness scalar than GM, one that uniformly amplifies shear and axial components of the combined loading response with a stronger contribution towards the combined tension and biaxial positive shear part of the loading response. The non-significant nonlinearity parameters indicate a similar extent of nonlinearity in the overall response. However, the GM showed a less negative $\alpha_1$ and a more positive $\alpha_2$, which indicates slightly weaker compression and stronger tension in terms of nonlinearity. Therefore, all the results confirm that tissue-type differences reside in the shear modulus parameters $(\mu_1 \, \& \,  \mu_2) $ rather than in the nonlinearity parameters $(\alpha_1 \, \& \,  \alpha_2) $. These observed findings generally agree with previous studies over brain regions. For instance, in this previous work \cite{hinrichsen2023inverse}, a one-term Ogden model was fitted to cyclic compression, tension, and torsional shear for different regions sequentially. The shear moduli reported were also higher in GM than in WM. Another study \cite{moran2014fitted} reported a two-term Ogden model fitted to multimodal testing of the brain, which showed the total shear modulus to be higher in GM than in WM. 

Within WM tissue, we compared the corpus callosum (CC) against all four WM lobes grouped together and referred to as corona radiata (CR), analogous to the same region reported in many previous studies. The comparison revealed total shear modulus $\mu$ to be significantly higher in corona radiata. This difference is nearly 4 times, and it's the largest effect size obtained in any of our regional comparison studies. This difference in total shear modulus is predominantly because of the first shear modulus $\mu_1$ parameter. Each of the regions enlisted under corona radiata had a higher median total shear modulus $\mu$ than the corpus callosum. This trend also agrees with previous studies performed over human brain tissue subjected to tension, compression, shear, and torsional shear tests \cite{budday2017mechanical,hinrichsen2023inverse}.

We also assessed bilateral symmetry by comparing left and right hemispheres over nine matched anatomical region pairs for all parameters. No significant differences between hemispheres were found, and no consistent direction of differences was found. This justifies pooling of both hemisphere specimens used throughout inter-lobe and pooled tissue type analyses. However, the assumption of mechanical symmetry between hemispheres is widely used in full-scale head/brain model simulations; it is rarely tested through inverse parameter identification. With this non-significant evidence, we can conclude that there is no evidence of asymmetry at the anatomical region level found in our study. 

\section{Limitations}
This study addressed several unexplored aspects of mechanical characterization and computational modeling in brain tissue mechanics; nevertheless, several limitations remain. The first and most important limitation is sample size. Only healthy subjects (with no neurological disease or tumors) were recruited, and written informed consent was obtained from a blood relative in each case. Due to the limited availability of cadavers and the lengthy procedures involved in subject recruitment, only five cadaver brains could be obtained within the project duration, which is a small number to support generalizable statistical inferences. A natural direction for future work is to construct larger cadaveric datasets for characterizing multiaxial and multimodal loading responses spanning different age groups, sex, and causes of death to include both demographic and spatial variability within subjects. The second limitation concerns the computational framework, DiffHYPER, which models the hyperelastic response but neglects the history-dependent viscoelastic response \cite{budday2017rheological} or more complex biphasic response \cite{greiner2021poro}. A further, more general limitation of inverse problems is the non-uniqueness of optimized parameter solutions. While this study included a global optimality analysis, the possibility of local minima for different experimental responses cannot be entirely ruled out.

\section{Conclusion}
This study characterized the multiaxial, multimodal mechanical behavior of the whole human brain. The resulting experimental data were used to calibrate a two-term Ogden hyperelastic model using a GPU-accelerated, differentiable hyperelasticity finite element solver and an inverse framework equipped with automatic differentiation and adjoint-method capabilities. Forward sensitivity analysis of the Ogden model parameters demonstrated the effectiveness of this modeling framework by decoupling the complex constitutive response of brain tissue under multiaxial loading. The first nonlinearity parameter ($\alpha_1$) was more sensitive during the combined shear and compression phase, while the second nonlinearity parameter ($\alpha_2$) showed the opposite trend, being more sensitive during the combined shear and tension phase of loading. Both shear modulus parameters ($\mu_1$ and $\mu_2$) showed comparable sensitivity in shear and axial response in both phases of combined loading directions. The gradients computed via automatic differentiation matched finite-difference gradients to within 0.05\% while being roughly three times faster on a GPU, confirming that DiffHYPER delivers both accurate and computationally efficient sensitivity estimates for nonlinear hyperelastic problems.

Among the simultaneous loading modes, the normal loading response dominated over the combined two-axis shear response. The tissue also showed a stiffer response in compression than in tension. The medulla oblongata was the softest brain region, whereas cortical GM in the left occipital lobe was the stiffest. GM was significantly stiffer than WM across the brain and exhibited more heterogeneous mechanical behavior than WM across all lobes. Brain tissue showed a symmetric mechanical response between the two hemispheres. Specimen preservation is another important factor to consider, as formalin preservation can increase the shear modulus by up to 100\% compared to normal saline preservation. To the best of the authors’ knowledge, this is the first study to explore the mechanical behavior of the whole brain under simultaneous multiaxial, multimodal loading and to identify corresponding hyperelastic parameters using a differentiable framework. The calibrated model for the whole human brain can support the development of realistic, full-scale brain simulations for applications such as neurosurgical planning, injury prevention, and the prediction and progression of neurodegenerative diseases.

\section*{CRediT authorship contribution statement}
SP:  Conceptualization, Methodology, Software (framework development \& code implementation), Investigation (experimental testing \& data Acquisition), Data curation, Visualization, Writing original draft, Writing - Review \& Editing. 

UG: Conceptualization, Methodology, Investigation (sample collection, specimen preparation, experimental testing, and data acquisition), Writing original draft, Writing - Review \& Editing.

V: Subject recruitment, Sample collection, Writing- Review \& Editing.

SL: Subject recruitment, Sample collection, Supervision, Writing - Review \& Editing.

AS: Conceptualization, Medical Expertise, Supervision, Funding acquisition, Project administration, Writing - Review \& Editing.

SR: Conceptualization, Supervision, Funding acquisition, Project administration, Writing - Review \& Editing.

\section*{Acknowledgement}
We gratefully acknowledge all individuals who contributed to the experimental work by providing human brain tissue samples. We extend our deepest gratitude to the donors and their families for making this research possible. 

\section*{Declaration of generative AI and AI-assisted technologies in the manuscript preparation process}
During the preparation of this work, we used ChatGPT in order to enhance grammar, spelling, and clarity during manuscript preparation and to create outline images of the brain in different planes. After using this tool, we reviewed and edited the content as needed and take full responsibility for the content of the published article.

\section*{Funding}
This work was supported by the Department of Health Research under the Ministry of Health and Family Welfare, Government of India (Grant no. DHR-ICMR/GIA/18/18/2020).

\section*{Conflict of Interest}
The authors declare that they have no known competing financial interests or personal relationships that could have appeared to influence the work reported in this paper.

\section*{Ethics statement}
This study was conducted with the approval of the Institute Ethics Committee of All India Institute of Medical Sciences Delhi (Ref. no: IEC-842/07.08.2020).

\bibliographystyle{unsrt}  
\bibliography{references}

\end{document}